\documentclass[12pt,a4paper]{article}
\usepackage[truedimen,margin=30mm]{geometry}
\usepackage{mathrsfs}
\usepackage{amssymb}
\usepackage{amsmath}
\usepackage{amsthm}
\usepackage{graphicx}
\usepackage{natbib}
\usepackage{chapterbib}
\usepackage{setspace}
\usepackage{times}
\usepackage{color}
\usepackage{titlesec}
\titleformat*{\section}{\large\bfseries}
\titleformat*{\subsection}{\itshape}
\usepackage{booktabs}
\usepackage{colortbl}
\usepackage{array}
\usepackage{enumitem}
\usepackage{needspace}
\usepackage{placeins}
\usepackage{float}
\floatstyle{ruled}
\newfloat{algorithm}{tbp}{loa}
\floatname{algorithm}{Algorithm}
\floatstyle{plain}
\newenvironment{algorithmic}[1][1]{
  \begin{enumerate}[label=\footnotesize\arabic*:,leftmargin=1.65em,labelsep=.45em,nosep]
  \newcommand{\Require}{\item[]\hspace*{-1.65em}\textbf{Require:}\ }
  \newcommand{\State}{\item}
}{\end{enumerate}}
\usepackage{caption}
\usepackage[hidelinks,bookmarksnumbered=true,bookmarksdepth=2,hypertexnames=false]{hyperref}

\newtheorem{thm}{Theorem}
\newtheorem{lem}{Lemma}
\newtheorem{cor}{Corollary}
\newtheorem{prp}{Proposition}

\makeatletter
\setlist{itemsep=2pt,topsep=3pt,parsep=0pt}
\providecommand{\NumDef}[2]{\expandafter\gdef\csname numX#1\endcsname{#2}}

\newcommand{\SimTauEucFix}{0.43}
\newcommand{\SimTauAffFix}{0.57}
\newcommand{\OMEUnitsDesign}{124}
\newcommand{\OMEChildrenDesign}{62}
\newcommand{\OMEAriCeil}{0.65}
\newcommand{\OMELoudMean}{45.38}
\newcommand{\OMELoudSd}{7.28}
\newcommand{\CalTauAffDen}{0.57}
\newcommand{\CalTauAffNb}{1.61}
\newcommand{\ReparamInvPmax}{0.86}
\newcommand{\ReparamLogPmax}{0.93}
\newcommand{\ScaleNoDispTau}{771}
\newcommand{\ScaleNoDispRadius}{3.6}
\newcommand{\NbTrueDistLo}{0.9}
\newcommand{\NbTrueDistHi}{2.2}
\newcommand{\ScaleAltEuc}{0.949}
\newcommand{\ZkPlainDenDiff}{0.010}
\newcommand{\ZkPlainNbFive}{1.00}
\newcommand{\FarMaxNb}{0.934}
\newcommand{\FarAtMaxNb}{1.8\times10^{3}}
\newcommand{\FarNineNb}{0.899}
\newcommand{\FarReachOme}{3.2\times10^{3}}
\newcommand{\BoundTauDen}{6.8}
\newcommand{\BoundTauNb}{11.0}
\newcommand{\BoundTauPoi}{8.5}
\newcommand{\BoundRatioLo}{6.5}
\newcommand{\BoundRatioHi}{12.0}
\newcommand{\TimeDenNone}{0.2}
\newcommand{\ResTau}[3]{\csname ResTau@#1@#2@#3\endcsname}
\newcommand{\Cp}[3]{\ifcsname Cp@#1@#2@#3\endcsname\csname Cp@#1@#2@#3\endcsname\else\PackageError{numbers}{undefined Cp #1 #2 #3}{}\fi}
\expandafter\gdef\csname ResTau@dens@unif@affcal\endcsname{0.57}
\newcommand{\TimeNbAffCalMin}{15}
\newcommand{\ZkXxGZero}{3.82}
\newcommand{\ZkXxSeEight}{0.012}
\newcommand{\PyVer}{3.12}
\newcommand{\NumpyVer}{2.5.4}
\newcommand{\ScipyVer}{1.18.1}
\newcommand{\TimeZkNbLo}{2.0}
\newcommand{\TimeZkNb}{3.8}
\newcommand{\OmeEucExtBad}{9}
\newcommand{\OmeEucExtN}{20}
\newcommand{\NbEucN}{12}
\newcommand{\NbEucLongBad}{10}
\newcommand{\NbEucShortBad}{28}
\newcommand{\NbEucShortN}{30}
\newcommand{\NbEucNinetyTau}{21.5}
\newcommand{\NbEucNinetyRerunN}{30}
\newcommand{\NbEucNinetyRerunBad}{10}
\newcommand{\NbEFEucTau}{4.16}
\newcommand{\NbEFEucNPois}{30}
\newcommand{\NbEFEucBadPois}{2}
\newcommand{\TvAffPkMax}{0.005}
\newcommand{\TvAffKmMax}{0.01}
\newcommand{\TvTau}{1.24}
\expandafter\gdef\csname Cp@dcp@spread@ari\endcsname{0.04}
\expandafter\gdef\csname Cp@ncp@spread@ari\endcsname{0.03}
\expandafter\gdef\csname Cp@pcp@spread@ari\endcsname{0.02}
\newcommand{\GridR}[3]{\ifcsname GridR@#1@#2@#3\endcsname\csname GridR@#1@#2@#3\endcsname\else\PackageWarningNoLine{numbers3}{undefined GridR #1 #2 #3}\textbf{n.a.}\fi}
\newcommand{\GridRZeroLo}[1]{\ifcsname GridRZeroLo@#1\endcsname\csname GridRZeroLo@#1\endcsname\else\PackageWarningNoLine{numbers3}{undefined GridRZeroLo #1}\textbf{n.a.}\fi}
\newcommand{\GridRZeroHi}[1]{\ifcsname GridRZeroHi@#1\endcsname\csname GridRZeroHi@#1\endcsname\else\PackageWarningNoLine{numbers3}{undefined GridRZeroHi #1}\textbf{n.a.}\fi}
\newcommand{\GridRMax}[1]{\ifcsname GridRMax@#1\endcsname\csname GridRMax@#1\endcsname\else\PackageWarningNoLine{numbers3}{undefined GridRMax #1}\textbf{n.a.}\fi}
\expandafter\gdef\csname GridR@dsix@o05@c095\endcsname{0.95}
\expandafter\gdef\csname GridRZeroLo@dsix\endcsname{0.97}
\expandafter\gdef\csname GridRZeroHi@dsix\endcsname{0.99}
\expandafter\gdef\csname GridRMax@dsix\endcsname{0.25}
\newcommand{\OmeAriLoAll}{0.53}
\newcommand{\OmeAriHiAll}{0.58}
\NumDef{allpairs.o0.k8}{3.0\times10^{-4}}
\NumDef{extra.below.aff.pois}{0.47}
\NumDef{extra.med.aff.pois}{0.51}
\NumDef{flag.maxdiff.U}{0.03}
\NumDef{flag.nb.sparse.n}{30}
\NumDef{flag.nb.sparse.nbad}{9}
\NumDef{flag.negbin.breakdown}{7 under a concentration of $0.01$, 6 under the Euclidean prior calibrated to $c=0.85$, 9 under the sparse finite mixture, 9 under the sparse finite mixture with a prior on $e_0$ and 8 under the calibrated affinity prior with $a=0.01$}
\NumDef{flag.negbin.max}{1.32}
\NumDef{flag.negbin.n}{39}
\NumDef{gain.cost}{4.6}
\NumDef{mom.g}{5.68}
\NumDef{mom.pk.k3.poisson.aff32}{0.91}
\NumDef{mom.pk.k3.poisson.mom}{0.95}
\NumDef{mrg.Omax}{0.10}
\NumDef{mrg.Omin}{0.02}
\NumDef{mrg.dU.negbin}{0.22}
\NumDef{mrg.dU.others.max}{0.04}
\NumDef{mrg.word.lowerO}{four}
\NumDef{ome.euc.rhat.bad}{6}
\NumDef{ome.euc.rhat.n}{40}
\NumDef{ome.sea.max}{0.02}
\NumDef{ome.sek.max}{0.03}
\NumDef{pall.aff.ome.k8}{0.06}
\NumDef{pall.aff.poisson.k8}{0.70}
\NumDef{reparam.dpk.euc.max}{0.07}
\NumDef{reparam.tau.aff.orig}{1.31}
\NumDef{reparam.tau.euc.lin}{11.09}
\NumDef{reparam.tau.euc.orig}{15.24}
\NumDef{verify.conc.max}{0.007}
\NumDef{xx.pk.k3.poisson.aff}{0.82}
\NumDef{zk.max}{35}
\NumDef{zk.min}{1}
\NumDef{m5.se.U}{0.07}
\NumDef{m5.se.viol}{0.04}
\newcommand{\NSetW}{six}
\NumDef{s6.nb.under.a001}{0.52}
\NumDef{s6.sw.over.aff.negbin}{0.03}
\NumDef{s6.sw.under.1.negbin}{0.09}
\NumDef{s6.sw.under.aff.negbin}{0.16}
\NumDef{s8.ari.maxdiff.aff}{0.03}
\NumDef{s8.elpd.maxdiff.aff}{0.002}
\NumDef{s8.se.krange}{0.10}
\NumDef{s8.se.post}{0.08}
\NumDef{mm.hi.dU.aff}{0.20}
\NumDef{mm.hi.dU.merge}{0.39}
\NumDef{mm.lo.dU.aff}{0.02}
\NumDef{mm.lo.dU.merge}{0.16}
\NumDef{mm.n}{30}
\NumDef{mm.n.hi}{8}
\NumDef{mm.n.lo}{22}
\NumDef{mm.true.ovl}{0.38}
\newcommand{\OmeBoot}[2]{\csname OmeBoot@#1@#2\endcsname}
\expandafter\gdef\csname OmeBoot@aff@win\endcsname{30}
\expandafter\gdef\csname OmeBoot@aff@n\endcsname{30}
\expandafter\gdef\csname OmeBoot@all@badeuc\endcsname{90}
\newcommand{\OmeSingle}[2]{\csname OmeSingle@#1@#2\endcsname}
\expandafter\gdef\csname OmeSingle@none@mean\endcsname{1.64}
\expandafter\gdef\csname OmeSingle@eucnl@mean\endcsname{0.62}
\expandafter\gdef\csname OmeSingle@aff@mean\endcsname{0.44}
\expandafter\gdef\csname OmeSingle@aff@win\endcsname{20}
\expandafter\gdef\csname OmeSingle@aff@n\endcsname{20}
\newcommand{\TrueConfPoiEucCal}{-15.5}
\newcommand{\TrueConfPoiAffCal}{-0.2}
\newcommand{\ZkSeFive}{0.06}
\newcommand{\ZkSeEight}{0.20}
\newcommand{\PostcheckMaxDiff}{0.002}
\newcommand{\VerifyDeltaMax}{0.13}
\newcommand{\Num}[1]{\ifcsname numX#1\endcsname\csname numX#1\endcsname\else\textbf{n.a.}\PackageWarning{numbers}{Missing number #1}\fi}

\makeatother
\newcommand{\OVL}{\mathrm{OVL}}
\newcommand{\Kplus}{K_{+}}
\newcommand{\Kmax}{K_{\max}}
\newcommand{\E}{\mathbb{E}}
\newcommand{\R}{\mathbb{R}}

\newcommand{\ind}{\mathbf{1}}
\DeclareMathOperator{\Dir}{Dirichlet}
\DeclareMathOperator{\Cat}{Categorical}
\renewcommand{\NSetW}{six}
\hypersetup{pdfauthor={Yuta Hayashida and Shonosuke Sugasawa},pdftitle={Repulsive Priors for Controlling Distributional Overlap in Bayesian Mixture Models}}

\title{{\bf Repulsive Priors for Controlling Distributional Overlap in Bayesian Mixture Models}\footnote{\today}}
\author{}
\date{}
\makeatletter
\newenvironment{referenceunit}[1]{
  \cbunit
  \def\@currentipfile{#1}
  \if@filesw
    \immediate\write\@mainaux{\string\@input{#1.aux}}
    \immediate\openout\@partaux="#1.aux"\relax
    \let\@auxout\@partaux
  \fi
}{
  \clearpage
  \if@filesw
    \immediate\closeout\@partaux
    \let\@auxout\@mainaux
  \fi
  \endcbunit
}
\makeatother

\begin{document}
\begin{referenceunit}{main-text}

\pdfbookmark[0]{Main text}{maintext}
\maketitle
\onehalfspacing
\vspace{-1.8cm}
\begin{center}
{\large Yuta Hayashida$^1$ and Shonosuke Sugasawa$^2$}
\bigskip

\noindent
$^1$Graduate School of Economics, Keio University\\
$^2$Faculty of Economics, Keio University
\end{center}

\vspace{0.2cm}
\begin{center}
{\bf \large Abstract}
\end{center}
\vspace{0cm}
\noindent
In Bayesian mixture models with independent component priors, several nearly identical components may represent a single group, complicating inference on the number of groups.
Repulsive priors discourage such redundancy, but parameter distances need not reflect distributional separation, and the effect of a given repulsion strength varies across models.
We propose a general framework for specifying repulsive priors in terms of distributional overlap. The user specifies a maximum acceptable overlap and the minimum prior probability of satisfying this criterion. We achieve this target by tuning the exponent of the squared Hellinger distance under the two-component prior. The proposed framework is invariant under reparameterization and applies to a wide range of mixture models, including density, regression and response-profile mixtures.
We show that the proposed prior can achieve overlap targets that parameter-based repulsive priors cannot.
We also establish posterior consistency for the mixture density and show that the posterior probability of underestimating the number of components decays exponentially, even when true overlaps exceed the specified threshold. Simulation studies show that the proposed approach reduces component redundancy and makes inference on the number of occupied components less sensitive to prior specification, with little change in predictive performance. An auditory perception application shows how this approach handles weakly informative parameters without manual variable exclusion.


\newpage
\doublespacing
\addtocontents{toc}{\protect\setcounter{tocdepth}{-1}}

\section{Introduction}\label{sec:intro}
Finite mixture models are widely used to describe heterogeneous populations and to identify groups of observations that share similar characteristics \citep{mcl2000,fruh2006}. In many applications, the number of such groups is itself of interest. A common Bayesian approach is to treat the number of mixture components as unknown and assign a prior distribution to it \citep[e.g.][]{richardson1997,miller2018}.
Inference on this number, however, is complicated by the fact that a single component can be replaced by several nearly identical components with little change in the overall mixture density. Consequently, mixtures with different numbers of components can provide nearly indistinguishable fits to the data.

When the component parameters are drawn independently from a common prior, there is little to discourage such redundant representations. Repulsive priors address this issue by assigning less probability to configurations containing similar components \citep{petralia2012,quinlan2018,xie2020}. A variety of constructions have been developed for this purpose, including pairwise interaction potentials, repulsive point processes and non-local priors \citep{xu2016,fuquene2019,quinlan2021,beraha2022,grazian2023,cremaschi2025}.
Despite these developments, how to construct repulsive priors that control the degree of separation between component distributions in a way that is interpretable across different mixture models remains largely unexplored.
Two fundamental issues arise in addressing this problem: how to measure similarity between components and how strongly to penalize it.

A natural way to measure similarity is through the distance between component parameters. In a Gaussian location mixture with a common variance, for example, two components become increasingly distinguishable as their means move apart. This correspondence between parameter distance and distributional separation, however, need not extend to more general component families.
Figure~\ref{fig:nb} illustrates this discrepancy for two negative binomial distributions with different dispersion parameters. The dispersion parameters are the same in both panels, yet the two distributions are much easier to distinguish at the higher common mean.
Similar discrepancies arise for Poisson rates near zero and for the lapse parameter of the psychometric model considered in Section~\ref{sec:ome}.

\begin{figure}[t]
\centering
\includegraphics[width=0.61\textwidth]{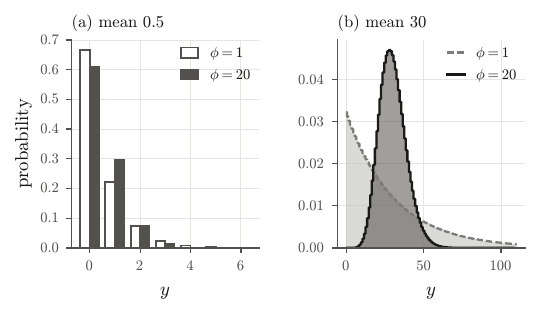}\hfill
\includegraphics[width=0.37\textwidth]{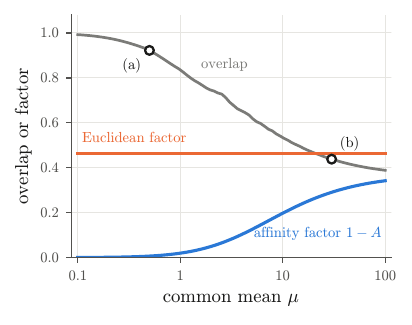}
\caption{Negative binomial distributions with $\phi=1$ and $\phi=20$ at common means of (a) $0.5$ and (b) $30$.
The right panel shows distributional overlap (gray) and the Euclidean (orange) and Hellinger-based (blue) repulsive factors as the common mean varies.}
\label{fig:nb}
\end{figure}

One approach to resolving this discrepancy is to tailor the distance to the structure of the component family. Examples include distances between fitted values in Gaussian regression mixtures \citep{hayashida2025} and Wasserstein distances between Gaussian components \citep{huang2026}. A more general approach is to measure similarity directly between the distributions induced by the component parameters. \citet{petralia2012} allow distances between component kernels in their formulation of repulsive mixtures, and \citet{fuquene2019} consider a non-local prior based on the squared Hellinger distance between Gaussian distributions.
Even when a suitable measure of similarity is available, the choice of repulsion strength remains challenging. Existing approaches to specifying this strength include prior separation criteria \citep{petralia2012}, summaries of parameter distances \citep{quinlan2017} and bimodality considerations for Gaussian mixtures \citep{fuquene2019}. The implications of a given strength for component separation can nevertheless vary substantially across models. For example, raising the squared Hellinger distance to a fixed power may discourage overlapping components effectively in one mixture model while leaving substantial prior probability of overlap in another. This raises two related questions: how to specify the desired degree of separation in a way that has a common interpretation across component families, and under what conditions a repulsive prior can actually achieve that separation.

In this paper, we develop a framework for constructing repulsive priors that control distributional overlap between mixture components. Our approach separates the specification of redundancy from the choice of the repulsive factor. We measure redundancy through the overlapping coefficient ($\OVL$), defined as the area under the pointwise minimum of two component densities \citep{weitzman1970,inman1989}. The appeal of this measure lies in its direct relationship with classification accuracy. Given two equally weighted components, the probability of correctly classifying a single observation under the Bayes rule is $1-\OVL/2$. The user can therefore specify how distinguishable two components should be and how frequently this degree of separation should occur under the prior.
To implement this approach, we construct a repulsive prior based on the Hellinger affinity \citep{bhattacharyya1943} between component distributions, which is closely related to distributional overlap and admits a closed-form expression for many component families.
We then calibrate the strength of repulsion to meet the specified overlap criterion under the two-component prior and use the same strength for any number of components.

Our contributions are threefold. First, we provide a parameterization-invariant framework for overlap calibration that accommodates density, regression and response-profile mixtures. Second, we establish sufficient conditions for attainability and construct examples in which parameter-distance penalties fail to achieve the prescribed separation at any strength. We further establish posterior Hellinger consistency and exponential exclusion of underfitted mixtures for a broader class of bounded soft repulsive priors. Third, we investigate the implications of overlap calibration for posterior inference through simulation studies and an application to auditory perception data. These studies demonstrate substantial reductions in sensitivity to the prior on the number of components and identify settings in which controlling distributional redundancy has limited effects on overfitting. {}
\section{Overlap-calibrated repulsive priors}\label{sec:model}

\subsection{Mixture model and distributional repulsion}\label{sec:hier}\label{sec:aff}
We consider $n$ independent observations $(y_i,x_i)$ ($i=1,\ldots,n$), where $y_i$ is a scalar or vector-valued response and $x_i$ is a vector of covariates.
We model the conditional distribution of $y_i$ given $x_i$ as a finite mixture of component densities $p(y\mid x,\theta)$ with respect to a common $\sigma$-finite measure, where $\theta\in\Theta\subset\mathbb{R}^q$.
Density estimation without covariates is included as a special case by omitting $x_i$.
Given a fixed repulsion strength $\tau\ge0$, the mixture hierarchy places a prior $p_K$ on $\{1,\dots,\Kmax\}$, a symmetric Dirichlet prior with concentration $a$ on the mixture weights, and a repulsive prior $\Pi_{\tau,K}$ on the component parameters:
\begin{equation}\label{eq:model}
\begin{aligned}
&y_i\mid z_i=k,\theta_{1:K}\sim p(\,\cdot\mid x_i,\theta_k), \qquad
(\theta_1,\dots,\theta_K)\mid K\sim\Pi_{\tau,K},
\qquad K\sim p_K, \\
&z_i\mid w \sim\Cat(w_1,\dots,w_K),
\qquad (w_1,\dots,w_K)\mid K\sim\Dir(a,\dots,a).
\end{aligned}
\end{equation}
Letting $n_k=\#\{i:z_i=k\}$, inference on the number of groups focuses on the number of occupied components $\Kplus=\#\{k:n_k>0\}$ \citep{miller2018,fruhwirth2021}.

The choice of $\Pi_{\tau,K}$ determines how strongly the model discourages redundant components. In constructing this prior, we distinguish between the measure used to specify redundancy and the measure used to induce repulsion: we use the overlapping coefficient ($\OVL$) for the former and the Hellinger affinity for the latter.
For two component distributions indexed by $\theta$ and $\theta'$, these quantities at a given covariate value $x$ are defined as \citep{bhattacharyya1943,matusita1955,weitzman1970,inman1989}
\begin{align*}
\OVL_x(\theta,\theta')&=\int\min\{p(y\mid x,\theta),\,p(y\mid x,\theta')\}\,dy,\\
A_x(\theta,\theta')&=\int\sqrt{p(y\mid x,\theta)\,p(y\mid x,\theta')}\,dy.
\end{align*}
Note that $A_x(\theta,\theta')$ denotes the Hellinger affinity at $x$.

In regression mixtures, two components may be well separated at some covariate values and nearly indistinguishable at others. To summarize their separation over the covariate space, we average both quantities with respect to a design probability measure $Q$ that does not depend on the responses $y$, writing $A(\theta,\theta')=\int A_x(\theta,\theta')\,dQ(x)$ and $\OVL(\theta,\theta')=\int\OVL_x(\theta,\theta')\,dQ(x)$. Depending on the application, $Q$ may represent a population covariate distribution, a fixed covariate grid or the empirical distribution of the observed covariates. These averages coincide with the exact affinity and overlap of the joint distributions $f_{\theta}(x,y)=q(x)p(y\mid x,\theta)$ under $X\sim Q$. Both quantities lie in $[0,1]$ and equal one if and only if the two conditional distributions agree $Q$-almost everywhere.

We define the affinity repulsive prior $\Pi_{\tau,K}$ through the density
\begin{equation}\label{eq:rep}
\pi_{\tau,K}(\theta_{1:K})=\frac{1}{Z_K(\tau)}\prod_{k=1}^{K}g_0(\theta_k)\prod_{1\le k<k'\le K}\{1-A(\theta_k,\theta_{k'})\}^{\tau},
\end{equation}
where $g_0$ is the density of a base prior $G_0$ on $\Theta$. The normalizing constant $Z_K(\tau)=\int\prod_{k=1}^{K}g_0(\theta_k)\prod_{k<k'}\{1-A(\theta_k,\theta_{k'})\}^{\tau}\,d\theta_{1:K}$ satisfies $Z_1(\tau)=1$ and $Z_K(\tau)\le1$, and is strictly positive whenever identical component distributions have $G_0^{2}$-probability zero.

The effect of the repulsive factor can be seen directly from~\eqref{eq:rep}. When two components induce identical distributions, their affinity equals one and the pairwise factor vanishes for any $\tau>0$. As the distributions become more distinct, their affinity decreases and the penalty weakens; increasing $\tau$ therefore favors configurations of more widely separated components. At $\tau=0$, the model reduces to an ordinary mixture of finite mixtures (MFM) with independent component parameters. Since $1-A(\theta,\theta')$ is the squared Hellinger distance, the unit-exponent case $\tau=1$ corresponds to the Hellinger-based non-local penalty considered for Gaussian mixtures by \citet{fuquene2019}, where the base-prior scale rather than an exponent is tuned to a bimodality criterion. Here we allow the exponent $\tau$ to vary and determine its value through the overlap criterion introduced in Section~\ref{sec:calib}.

Explicitly dividing by $Z_K(\tau)$ in~\eqref{eq:rep} preserves the marginal prior $p_K$ on $K$, preventing repulsion from confounding the prior on the number of components \citep{beraha2022,cremaschi2025}. For theoretical analysis and empirical comparison, we also consider the general pairwise form $\prod_{k<k'}\{1-\rho(\theta_k,\theta_{k'})\}^{\tau}$ for a symmetric similarity $\rho:\Theta\times\Theta\to[0,1]$ satisfying $\rho(\theta,\theta)=1$. As a parameter-distance benchmark \citep{quinlan2017}, the Euclidean repulsive prior sets $\rho_E(\theta,\theta')=\exp\{-\tfrac12\|\Lambda^{-1}(\theta-\theta')\|^{2}\}$, where $\Lambda$ is the diagonal matrix of prior standard deviations of $\theta$.

\subsection{Specifying the overlap target}\label{sec:calib}\label{sec:criterion}
The exponent $\tau$ in~\eqref{eq:rep} governs the strength of repulsion, but its numerical value offers little direct guidance on how distinct the resulting components will be. We therefore specify the desired degree of separation in terms of the overlap between component distributions and use this specification to determine $\tau$.

As noted in Section~\ref{sec:intro}, the overlapping coefficient has a direct interpretation in terms of classification. Suppose that a single observation is drawn from one of two equally weighted components. Under the design measure $Q$, the highest achievable probability of correctly identifying its generating component is the design-averaged Bayes classification accuracy $1-\OVL(\theta,\theta')/2$ \citep{maitra2010}.
For example, an overlap of at most $0.5$ corresponds to a Bayes classification accuracy of at least $75\%$. For two equally weighted Gaussian components with a common variance, this criterion allows closer means than the bimodality criterion of \citet{fuquene2019}.

A prior on the component parameters induces a distribution over such pairwise overlaps. We can therefore specify both an acceptable overlap threshold $\OVL^{*}\in(0,1)$ and a probability $c\in(0,1)$ with which two components drawn from the two-component prior $\Pi_{\tau,2}$ should meet this criterion. Letting $\kappa(\tau)=\Pi_{\tau,2}\{\OVL(\theta_1,\theta_2)\le\OVL^{*}\}$, we define the calibrated strength as
\[
\tau^{*}(\OVL^{*},c)=\inf\{\tau\ge0:\kappa(\tau)\ge c\},
\]
with $\tau^{*}=0$ whenever $\kappa(0)\ge c$. Throughout our main experiments, we use the default target $(\OVL^{*},c)=(0.5,0.95)$.
The target $(\OVL^{*},c)$ has the same interpretation across models, although the strength required to achieve it depends on the base prior $G_0$ \citep{gelman2017}, the design measure $Q$ and the component family. We illustrate this dependence in Section~\ref{sec:sim-cal}. Since both $\OVL$ and $A$ depend only on the component distributions, any one-to-one reparameterization leaves $\kappa$, $Z_K$, $\tau^*$ and the posterior distribution of $\Kplus$ unchanged provided that $G_0$ is transformed accordingly.

Calibration concerns a single pair of components under $\Pi_{\tau,2}$. We transfer the calibrated strength unchanged to all $K$, without guaranteeing marginal or simultaneous overlap probabilities for $K>2$ or imposing a bound on posterior overlap; we examine these quantities empirically in Section~\ref{sec:sim}.

\subsection{Hellinger affinity and computation}\label{sec:props}\label{sec:fisher}
A direct repulsive factor $(1-\OVL)^{\tau}$ is also possible, but $\OVL$ often lacks a convenient closed form outside simple location families and would require numerical or Monte Carlo integration inside every MCMC update. By contrast, whenever each conditional component belongs to an exponential family $p(y\mid x,\theta)=h(y)\exp\{\eta(x,\theta)^{\top}T(y)-\psi(\eta(x,\theta))\}$ with natural parameters $\eta=\eta(x,\theta)$ and $\eta'=\eta(x,\theta')$, the affinity at $x$ has the closed form \citep{jebara2004,nielsen2011}
\[
A_x(\theta,\theta')=\exp\Bigl[\psi\Bigl(\frac{\eta+\eta'}{2}\Bigr)-\frac{\psi(\eta)+\psi(\eta')}{2}\Bigr],
\]
and when the $J$ responses of a profile are independent under both $\theta$ and $\theta'$, the joint affinity factors into the product of marginal affinities. Evaluating only $A$ during MCMC confines $\OVL$ computations to one-time calibration and diagnostics. Family-specific closed forms, including the Gaussian regression fitted-value distance of \citet{hayashida2025}, are tabulated in Section~\ref{sec:s-proofs}; for component-specific negative binomial dispersions, $A$ is computed by truncated summation.

Locally around identical components, if $\theta\mapsto f_{\theta}^{1/2}$ is differentiable in quadratic mean with design-averaged Fisher information matrix $\bar I(\theta)=\int I_x(\theta)\,dQ(x)$, then as $\delta\to0$,
\[
1-A(\theta,\theta+\delta)=\frac{1}{8}\,\delta^{\top}\bar I(\theta)\,\delta+o(\|\delta\|^{2}).
\]
This expansion provides a local interpretation of distributional repulsion. A parameter displacement along a weakly informative direction produces a smaller change in the component distribution and consequently remains subject to stronger repulsion. For $\tau>0$, along any fixed direction with positive Fisher information, the repulsive factor $\{1-A(\theta,\theta+\delta)\}^{\tau}$ vanishes at order $2\tau$, connecting overlap calibration to the local behavior of non-local priors (Section~\ref{sec:s-proofs}). The psychometric application in Section~\ref{sec:ome} illustrates the practical importance of this distinction.
\section{Theoretical properties}\label{sec:theory}
The calibration introduced in Section~\ref{sec:calib} presupposes that some finite repulsion strength can achieve the prescribed overlap probability. This need not hold for an arbitrary repulsive factor. In this section, we first establish a general sufficient condition for attainability and examine how it distinguishes affinity-based repulsion from distance-based alternatives. We then investigate whether the resulting prior can suppress genuine components when their true overlap exceeds the specified threshold.

\subsection{Attainability of overlap calibration}\label{sec:cond}\label{sec:aff-ok}
To analyze general repulsive factors of the form $\{1-\rho(\theta,\theta')\}^{\tau}$ on a common footing, write $r(\theta,\theta')=-\log\{1-\rho(\theta,\theta')\}\in[0,\infty]$ for the pairwise penalty, so that the repulsive factor becomes $e^{-\tau r(\theta,\theta')}$ and $\kappa(\tau)$, $\tau^{*}$ are defined under $(1-\rho)^{\tau}$. The key to attainability is the relative rate at which repulsion downweights different pairs. Suppose that a set of sufficiently separated pairs has positive base-prior probability and incurs a uniformly smaller penalty than every redundant pair. As the strength $\tau$ increases, the prior mass of redundant pairs then decays exponentially relative to that of the separated set. The following theorem formalizes this argument; all proofs are deferred to Section~\ref{sec:s-proofs}.

\Needspace{10\baselineskip}
\begin{thm}[Calibration]\label{thm:calib}
Suppose that there are nondecreasing functions $r_{\mathrm{lo}},r_{\mathrm{hi}}:[0,1]\to[0,\infty]$ and a threshold $o_0\in(0,\OVL^{*})$ such that
\begin{enumerate}[label=(\roman*)]
\item $r_{\mathrm{lo}}\{\OVL(\theta,\theta')\}\le r(\theta,\theta')\le r_{\mathrm{hi}}\{\OVL(\theta,\theta')\}$ for $G_0^{2}$-almost every $(\theta,\theta')$,
\item $r_{\mathrm{hi}}(o_0)<r_{\mathrm{lo}}(\OVL^{*})<\infty$,
\item $G_0^{2}\{\OVL(\theta,\theta')\le o_0\}>0$.
\end{enumerate}
Then, for every $\tau\ge0$,
\begin{equation}\label{eq:tailbound}
1-\kappa(\tau)\le\frac{\exp\bigl[-\tau\{r_{\mathrm{lo}}(\OVL^{*})-r_{\mathrm{hi}}(o_0)\}\bigr]}{G_0^{2}\{\OVL(\theta,\theta')\le o_0\}} .
\end{equation}
Hence $\kappa(\tau)\to1$ as $\tau\to\infty$, and for every $c\in(0,1)$,
\begin{equation}\label{eq:taubound}
\tau^{*}(\OVL^{*},c)\le\frac{\log\{1/(1-c)\}+\log[1/G_0^{2}\{\OVL(\theta,\theta')\le o_0\}]}{r_{\mathrm{lo}}(\OVL^{*})-r_{\mathrm{hi}}(o_0)} .
\end{equation}
\end{thm}

Theorem~\ref{thm:calib} reduces attainability to a structural separation check: whenever well-separated pairs ($\OVL\le o_0$) have positive $G_0^{2}$-mass and strictly smaller penalty than redundant pairs ($\OVL>\OVL^{*}$), $1-\kappa(\tau)$ decays exponentially in $\tau$ and $\tau^{*}(\OVL^{*},c)$ is finite for every $c\in(0,1)$. An analogous bound holds for all pairs of $K\ge3$ components under the simultaneous-separation condition $\binom{K}{2}r_{\mathrm{hi}}(o_0)<r_{\mathrm{lo}}(\OVL^{*})$ and $G_0^{K}\{\max_{k<k'}\OVL(\theta_k,\theta_{k'})\le o_0\}>0$ (Section~\ref{sec:s-proofs}).

For the affinity prior, sharp universal inequalities \citep{kailath1967,tsybakov2009} tie $A$ directly to $\OVL$.

\begin{lem}[Overlap and affinity]\label{prop:bounds}
For all $\theta,\theta'$,
\[
\OVL(\theta,\theta')\le A(\theta,\theta')\le\sqrt{\OVL(\theta,\theta')\{2-\OVL(\theta,\theta')\}} .
\]
Both bounds are attained for every overlap in $(0,1)$ by suitable pairs of distributions.
\end{lem}

Lemma~\ref{prop:bounds} traps the affinity penalty in a sharp, distribution-free band determined by $\OVL$ alone,
\begin{equation}\label{eq:band}
\log\frac{1}{1-\OVL}\;\le\;-\log(1-A)\;\le\;-\log\Bigl(1-\sqrt{\OVL(2-\OVL)}\Bigr),
\end{equation}
verifying condition~(i) of Theorem~\ref{thm:calib} with $r_{\mathrm{lo}}(o)=-\log(1-o)$ and $r_{\mathrm{hi}}(o)=-\log\{1-\sqrt{o(2-o)}\}$. Condition~(ii) holds whenever $o_0<1-\sqrt{1-(\OVL^{*})^2}$, which gives the following result.

\begin{cor}[Calibration of the affinity prior]\label{cor:aff}
Let $\OVL^{*}\in(0,1)$ and suppose that $G_0^{2}\{\OVL(\theta,\theta')\le o_0\}>0$ for some $o_0<1-\sqrt{1-(\OVL^{*})^{2}}$. Then the conclusions of Theorem~\ref{thm:calib} hold for the affinity repulsive prior, and $\kappa(\tau)\to1$ as $\tau\to\infty$ and $\tau^{*}(\OVL^{*},c)$ is finite for every $c\in(0,1)$.
\end{cor}

For the default threshold $\OVL^{*}=0.5$, a sufficient condition for calibration is that the base prior assign positive probability to pairs with overlap below $1-\sqrt{3}/2\approx0.134$ (Corollary~\ref{cor:aff}). The upper bound in~\eqref{eq:taubound} can be conservative. In the Gaussian location, negative binomial regression and Poisson regression examples, the calibrated strengths are all substantially smaller than the corresponding bounds (Section~\ref{sec:s-scales}).

\subsection{Limitations of distance-based repulsion}\label{sec:param-fail}
The guarantee for affinity-based repulsion relies on the fact that distributions with substantial overlap necessarily incur a non-negligible penalty. Most existing repulsive priors \citep{petralia2012,quinlan2017,xie2020}, as well as the Wasserstein prior of \citet{huang2026}, instead use a penalty $r(\theta,\theta')=\omega\{d(\theta,\theta')\}$ that decreases with a distance $d$, where $\omega$ is nonincreasing and $\omega(L)\to0$ as $L\to\infty$. Such penalties need not share this property.

Consider a Poisson component parameterized by its log-rate $\theta$.
For example, Poisson distributions with log-rates $-10$ and $-100$ both place almost all their mass at zero. More generally, the two log-rates can be arbitrarily far apart even when the distributions are arbitrarily close.

Such pairs pose a difficulty for any penalty that vanishes as the distance increases. Whether this difficulty prevents calibration depends on how frequently these pairs occur under the base prior $G_0$. The following proposition makes this distinction precise.

\begin{prp}[Penalties that decrease with a distance]\label{prop:fail}
Let $r=\omega\circ d$ with $\omega:[0,\infty)\to[0,\infty]$ nonincreasing and $\omega(L)\to0$ as $L\to\infty$.
\begin{enumerate}[label=(\alph*)]
\item Suppose that, for some $o_1>0$ and every $L>0$, $G_0^{2}\{d\ge L,\ \OVL\ge o_1\}>0$. Then there is no nondecreasing function $r_{\mathrm{lo}}$ with $r_{\mathrm{lo}}(o_1)>0$ and $r_{\mathrm{lo}}(\OVL)\le r$ almost everywhere. In particular, conditions (i) and (ii) of Theorem~\ref{thm:calib} cannot hold for any $\OVL^{*}\le o_1$.
\item Suppose that $\omega>0$, that $G_0^{2}\{d\ge L\}>0$ for every $L$, and that both $G_0^{2}\{\OVL>\OVL^{*}\mid d\ge L\}$ and $G_0^{2}\{\OVL>\OVL^{*}\mid d>L\}$ tend to $p_{\infty}$ as $L\to\infty$. Then $\kappa(\tau)\to1-p_{\infty}$ as $\tau\to\infty$.
\item Suppose that $G_0^{2}\{\omega(d)<\infty\}>0$ and that there exists $\epsilon\in(0,1)$ such that $G_0^{2}\{\OVL>\OVL^{*}\mid d\ge L\}\ge\epsilon$ for every $L\ge0$ with $G_0^{2}\{d\ge L\}>0$, and $G_0^{2}\{\OVL>\OVL^{*}\mid d>L\}\ge\epsilon$ for every $L\ge0$ with $G_0^{2}\{d>L\}>0$. Then $\sup_{\tau\ge0}\kappa(\tau)\le1-\epsilon$.
\end{enumerate}
\end{prp}

Parts~(a) and~(b) characterize failures of the sufficient condition and of calibration at large strengths, respectively. In particular, part~(a) holds for every $o_1<1$ in negative binomial regression (large dispersions), Poisson regression (strongly negative intercepts), the psychometric model of Section~\ref{sec:ome} (small lapse rates), and Wasserstein distance for normal components with unrestricted scale or Poisson components (Section~\ref{sec:s-proofs}). Part~(c) rules out calibration at any strength $\tau\ge0$ whenever $c>1-\epsilon$. For example, Section~\ref{sec:s-proofs} constructs a Poisson mixture $Y\mid\theta\sim\mathrm{Poisson}(e^{\theta})$ with an asymmetric Laplace base prior for which Corollary~\ref{cor:aff} guarantees affinity calibration for every $(\OVL^{*},c)\in(0,1)^{2}$, whereas any nonincreasing penalty on $|\theta-\theta'|$ satisfies
\[
\sup_{\tau\ge0}\kappa(\tau)\le1-\frac{(\log2)^{2}}{5}\approx0.904
\]
at $\OVL^{*}=0.5$, preventing calibration to $c=0.95$ at any strength. Under this base prior, redundant pairs with strongly negative log-rates retain a non-vanishing share of every upper distance set $\{d\ge L\}$, obstructing calibration regardless of the repulsion strength.

\subsection{Posterior consistency and underfitting}\label{sec:post-prop}
A natural concern is whether setting a strict threshold $\OVL^{*}$ can suppress distinct true components whose overlap exceeds $\OVL^{*}$. The following result addresses this concern for a broader class of bounded soft repulsive priors: the essential requirement is that the prior retains positive mass near the true component configuration, even when some true pairs would be regarded as redundant under the calibration criterion.

Consider independent observations $U_1,\dots,U_n\sim f_0$, where $U_i=Y_i$ in density estimation and $U_i=(X_i,Y_i)$ with $X_i\stackrel{\mathrm{i.i.d.}}{\sim}Q_0$ in regression mixtures. Let $f_0=\sum_{j=1}^{K_0}w_{0j}f_{\theta_{0j}}$ with $1\le K_0\le\Kmax$, $w_{0j}>0$ and $\sum_{j=1}^{K_0}w_{0j}=1$; let $\mathcal{M}_k$ be the class of $k$-component mixtures, and let $H$ be the Hellinger distance with respect to $Q_0$. For each $k\in\{1,\dots,\Kmax\}$, consider a bounded soft repulsive prior $\pi_{\tau,k}(\theta_{1:k})=Z_k(\tau)^{-1}\psi_{\tau,k}(\theta_{1:k})\prod_{j=1}^{k}g_0(\theta_j)$ with $0\le\psi_{\tau,k}\le1$ and $Z_k(\tau)>0$ ($\psi_{\tau,1}\equiv1$). Write $\tilde\Pi_{\tau,k}=\Dir(a,\dots,a)\times\Pi_{\tau,k}$ and $\Pi_{\tau}=\sum_{k=1}^{\Kmax}p_K(k)\,\tilde\Pi_{\tau,k}$, with $\tilde\Pi_{0,k}$ and $\Pi_0$ denoting their independent ($\psi\equiv1$) counterparts.

\begin{thm}[Posterior consistency and exponential exclusion of underfitted mixtures]\label{prop:posterior}
Fix $\tau\ge0$ and suppose that $p_K(k)>0$ and $Z_k(\tau)>0$ for all $k\in\{1,\dots,\Kmax\}$. Assume that: (i) for $K_0\ge2$, there exist neighborhoods $U_j$ of $\theta_{0j}$ ($j=1,\dots,K_0$) and $c_1>0$ such that $\psi_{\tau,K_0}\ge c_1$ on $U=\prod_{j=1}^{K_0}U_j$, and for every $\epsilon>0$ and product neighborhood $V\subset U$ of $\theta_{0,1:K_0}$, $\tilde\Pi_{0,K_0}\{(w,\theta):\theta\in V,\ \mathrm{KL}(f_0\|f_{K_0,w,\theta})<\epsilon\}>0$ (for $K_0=1$, the same KL support holds on neighborhoods of $\theta_{01}$); (ii) there exist sieves $\mathcal{F}_n\subset\bigcup_{k=1}^{\Kmax}\mathcal{M}_k$ and $c_0>0$ such that $\Pi_0(\mathcal{F}_n^{c})\le e^{-c_0n}$ and, for every $\eta>0$, $\log N(\eta,\mathcal{F}_n,H)=o(n)$; (iii) for $K_0\ge2$, $\eta_0:=\inf_{1\le k<K_0,\,f\in\mathcal{M}_k}H(f_0,f)>0$.
Then, under model~\eqref{eq:model} with $\Pi_{\tau}$, we have
\begin{enumerate}[label=(\alph*)]
\item for every $\eta>0$, $\Pi_{\tau}\{H(f,f_0)>\eta\mid U_{1:n}\}\to0$, $P_0^{\infty}$-almost surely;
\item even if $\OVL(\theta_{0j},\theta_{0j'})>\OVL^{*}$ for one or more true pairs, $\Pr(K<K_0\mid U_{1:n})\to0$ and $\Pr(\Kplus<K_0\mid U_{1:n})\to0$, $P_0^{\infty}\text{-almost surely}$, both at an exponential rate in $n$.
\end{enumerate}
\end{thm}

\begin{cor}[Affinity prior under a general fixed repulsion design]\label{cor:post-aff}
Consider the affinity prior~\eqref{eq:rep} defined with any fixed (non-empirical) design measure $Q_R$, possibly distinct from $Q_0$. Suppose that $A_{Q_R}(\theta_{0j},\theta_{0j'})<1$ for all $j\ne j'$, that $\theta\mapsto p(\,\cdot\mid\cdot,\theta)$ is continuous in $Q_R$-averaged Hellinger distance at each $\theta_{0j}$, and that the KL support condition of Theorem~\ref{prop:posterior}(i) together with~(ii)--(iii) holds under $Q_0$. Then conclusions~(a) and~(b) of Theorem~\ref{prop:posterior} hold for every fixed $\tau\ge0$.
\end{cor}

Extending exclusion from $K$ to $\Kplus$ requires controlling allocations to underfitted sub-mixtures even when $K\ge K_0$ (Section~\ref{sec:s-posterior}). Theorem~\ref{prop:posterior} permits true overlaps above $\OVL^{*}$ while ruling out asymptotic underfitting, but does not establish exclusion of surplus components ($\Kplus>K_0$) or recovery of individual mixing atoms. Corollary~\ref{cor:post-aff} directly covers the fixed quadrature design $Q_R\ne Q_0$ used in our regression simulations; empirical design measures introduce data dependence and require additional arguments.
\section{Posterior computation}\label{sec:algo}

Before observing the data, we perform two one-time computations for a specified target $(\OVL^{*},c)$: calibrating $\tau^{*}$ and tabulating $\hat Z_1(\hat\tau),\dots,\hat Z_{\Kmax}(\hat\tau)$. Both depend only on the component family, base prior $G_0$, design measure $Q$ and $(\OVL^{*},c)$, so they are computed once and reused across data sets sharing $Q$ and across priors on $K$.

We first calibrate the repulsion strength $\tau$ by estimating $\kappa(\tau)$ via self-normalized importance sampling.
Specifically, we draw $M$ independent pairs $(\theta_j,\theta'_j)$ from $G_0^2$ and compute
\[
\hat\kappa(\tau)=\frac{\sum_{j=1}^{M}v_j(\tau)\ind\{\OVL(\theta_j,\theta'_j)\le\OVL^{*}\}}{\sum_{j=1}^{M}v_j(\tau)},
\qquad v_j(\tau)=\{1-A(\theta_j,\theta'_j)\}^{\tau}.
\]
We evaluate $\hat\kappa(\tau)$ over a grid of candidate values of $\tau$, including zero, using the same set of pairs.
To account for Monte Carlo uncertainty, we initially select the smallest grid point at which a lower confidence bound for $\kappa(\tau)$ reaches $c$.
We then validate this choice using an independent sample of pairs, increasing $\tau$ along the grid if necessary to satisfy the same criterion.
Details of the calibration procedure are provided in Algorithm~\ref{alg:s-cal} in Section~\ref{sec:s-sampler}.

We next consider the estimation of the normalizing constants $Z_1(\hat\tau),\dots,Z_{\Kmax}(\hat\tau)$, where $\hat\tau$ denotes the calibrated repulsion strength.
While the normalizing constant $Z_K(\hat\tau)$ cancels from the Metropolis--Hastings acceptance ratios for fixed $K$, a move from $K$ to $K'$ requires the ratio $Z_K(\hat\tau)/Z_{K'}(\hat\tau)$.
Omitting the normalizing constants from~\eqref{eq:rep} would change the marginal prior on $K$ to $\widetilde p_K(k)\propto p_K(k)Z_k(\hat\tau)$, potentially inducing a strong preference for smaller values of $K$.
Since direct Monte Carlo estimation becomes increasingly inefficient as $K$ and $\hat\tau$ increase, we estimate the normalizing constants using a flat-histogram Markov chain over $(K,\theta_{1:K})$ without using the observed responses \citep{wang2001,atchade2010}.
The resulting estimates $\hat Z_1,\dots,\hat Z_{\Kmax}$ are computed once before posterior sampling.
The effect of approximation errors on the posterior distribution is quantified in terms of total variation distance in Proposition~\ref{prop:s-table} of Section~\ref{sec:s-sampler}.
Details of the estimation procedure and numerical validation are provided in Section~\ref{sec:s-zk}.

Finally, given $\hat\tau$ and $\hat Z_{1:\Kmax}$, we sample from the posterior using a conditional MFM sampler that retains empty components \citep{argiento2022,beraha2022}.
At each iteration, we update the allocation variables and mixture weights via Gibbs sampling and the component parameters via adaptive random-walk Metropolis--Hastings steps.
We further update $K$ through birth/death and split/merge moves \citep{richardson1997,hayashida2025}, incorporating the ratio $\hat Z_K/\hat Z_{K'}$ into the acceptance probability for a proposed move from $K$ to $K'$.
Each iteration requires $O(nK)$ likelihood evaluations and $O(K^2)$ affinity evaluations.
The detailed sampling procedure and acceptance ratios are provided in Algorithm~\ref{alg:s-mcmc} of Section~\ref{sec:s-sampler}.
\section{Simulation studies}\label{sec:sim}

We examine whether calibrating repulsive priors to a common overlap target improves recovery of the true number of components and reduces sensitivity to prior specification across mixture models. We also study what happens when two true components overlap more than the specified threshold.

\subsection{Experimental design}\label{sec:sim-setup}

We consider the five mixture models listed in Table~\ref{tab:settings}.
The sample size is set to $n=600$ for all models, with an additional setting of $n=50$ for Poisson regression.
For each combination of model and sample size, we conduct $30$ simulation replications.
In each replication, we generate two independent samples of size $n$, one for model fitting and the other for evaluating predictive performance.
In all five models, the overlap between adjacent components is below the default threshold of $0.5$.
Details of the true component parameters, the base priors $G_0$ and the design measure $Q_R$ used for the regression mixtures are provided in Section~\ref{sec:s-scales}.

\begin{table}[t]
\centering
\caption{Simulation settings and calibration results for $(\OVL^{*},c)=(0.5,0.95)$. We report the calibrated strengths and the corresponding probabilities. For comparison, $\kappa(0)$ is the probability without repulsion and $\hat\kappa(\tau_{\mathrm{fix}})$ uses the affinity strength calibrated for the univariate Gaussian location model. $^{\dagger}$The target was not reached on the grid. We report the largest strength evaluated and use $c=0.85$ ($\hat\tau=4.16$) for posterior fitting with the Euclidean prior in negative binomial regression.}
\label{tab:settings}
\footnotesize\setlength{\tabcolsep}{2.6pt}
\begin{tabular}{@{}lccccccccc@{}}
\toprule
& & & & & \multicolumn{3}{c}{Affinity} & \multicolumn{2}{c}{Euclidean}\\
\cmidrule(lr){6-8}\cmidrule(lr){9-10}
Model & $K_0$ & $n$ & \shortstack{Adjacent\\overlaps} & $\kappa(0)$ & $\hat\tau$ & $\hat\kappa(\hat\tau)$ & $\hat\kappa(\tau_{\mathrm{fix}})$ & $\hat\tau$ & $\hat\kappa(\hat\tau)$\\
\midrule
Gaussian location & 3 & 600 & 0.13, 0.13 & 0.81 & 0.57 & 0.951 & 0.951 & 0.43 & 0.951\\
Gaussian, two dimensions & 3 & 600 & 0.27, all & 0.82 & 0.80 & 0.951 & 0.929 & 0.98 & 0.952\\
Binomial regression & 3 & 600 & 0.34, 0.34 & 0.82 & 1.04 & 0.952 & 0.914 & 1.04 & 0.952\\
Poisson regression & 2 & 600, 50 & 0.35 & 0.79 & 1.31 & 0.952 & 0.891 & 15.24 & 0.952\\
Negative binomial regression & 3 & 600 & 0.38, 0.30 & 0.71 & 1.61 & 0.952 & 0.841 & $1000^{\dagger}$ & $0.932^{\dagger}$\\
\bottomrule
\end{tabular} {}
\end{table}

Unless otherwise stated, we use a truncated Poisson prior $p_K(k)\propto 1/k!$ on $K$ with $\Kmax=8$ and set $a=1$. To assess sensitivity to $p_K$, we also consider geometric $p_K(k)\propto 0.9^{k-1}$ \citep{miller2018}, beta-negative-binomial $K-1\sim\mathrm{BNB}(1,4,3)$ \citep{fruhwirth2021} and uniform \citep{richardson1997} priors on the same support. We compare the prior without repulsion ($\tau=0$) with the Euclidean and affinity priors using the strengths specified in Table~\ref{tab:settings}. Additional comparators, including sparse finite mixtures and the dynamic MFM, are described in Sections~\ref{sec:s-asweep} and~\ref{sec:s-more}.

For each fit we record $\E(\Kplus\mid y)$, the recovery, overestimation and underestimation probabilities $\Pr(\Kplus=K_0\mid y)$, $\Pr(\Kplus>K_0\mid y)$ and $\Pr(\Kplus<K_0\mid y)$, and the posterior redundancy probability $\Pr(\OVL_{\max}>0.5\mid y)$ among occupied pairs. Sensitivity to $p_K$ is measured by the range of $\E(\Kplus\mid y)$ over the four priors on $K$ \citep{berger1990}, and sensitivity to $a$ by the mean absolute change in $\E(\Kplus\mid y)$ from $a=1$ to $0.01$ under the truncated Poisson prior. Clustering and predictive fit are assessed by the adjusted Rand index (ARI; \citealp{hubert1985}) of the partition point estimate \citep{dahl2006} and held-out expected log predictive density (ELPD).
In negative binomial regression, convergence problems arose mainly in fits using sparse finite mixtures, small values of $a$ or the Euclidean prior. Section~\ref{sec:s-sampler} and Section~\ref{sec:s-devconv} give the MCMC settings and convergence diagnostics.

\subsection{Calibration across model families}\label{sec:sim-cal}

Table~\ref{tab:settings} shows that the proposed affinity prior achieves the specified overlap target in all five models.
However, applying the strength calibrated for the univariate Gaussian location model to the other models fails to achieve the same target, highlighting the importance of model-specific calibration.
For the Euclidean prior, the required strength varies considerably across models (Figure~\ref{fig:cal}).
In particular, in negative binomial regression, the prior probability $\kappa(\tau)$ remains below the target and eventually decreases as $\tau$ increases (Figure~\ref{fig:s-far}).
Since strong Euclidean repulsion also leads to poor mixing of the Markov chains in this model, we adopt a less stringent target of $c=0.85$ for the Euclidean prior in the subsequent analysis.

Another limitation of the Euclidean prior is its dependence on parameterization.
As illustrated in Figure~\ref{fig:cal}(b), changing the parameterization of the dispersion from $\log\phi$ to $1/\phi$ substantially alters the calibration curve.
A similar sensitivity is observed in Poisson regression, where a linear reparameterization of the regression coefficients affects both the calibrated strength and posterior inference on $\Kplus$.
The proposed affinity prior is invariant to such reparameterizations (Section~\ref{sec:s-reparam}).

\begin{figure}[t]
\centering
\includegraphics[width=0.95\textwidth]{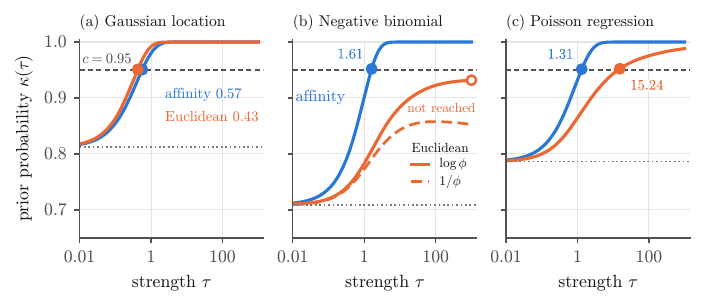}
\caption{Prior probability $\kappa(\tau)$ of an overlap of at most $0.5$ as a function of the repulsion strength $\tau$.
The horizontal dashed line indicates the target probability $c=0.95$.
Filled circles indicate calibrated strengths and open circles indicate cases where the target is not reached.
In (b), the Euclidean distance is based on $\log\phi$ (solid) or $1/\phi$ (dashed).}
\label{fig:cal}
\end{figure}

Finally, we examine how calibration based on two components carries over to larger mixtures.
Even at $K=8$, the prior probability that a randomly selected pair satisfies the overlap criterion remains close to the target under the calibrated affinity prior.
However, the probability that all pairs simultaneously satisfy the criterion is considerably lower and varies across models (Section~\ref{sec:s-pairs}).

\subsection{Posterior inference and prior sensitivity}\label{sec:sim-prior}\label{sec:sim-post}\label{sec:sens}\label{sec:conc}

We investigate whether discouraging redundant components improves recovery of the true number of components and reduces sensitivity to prior specification. Table~\ref{tab:post} summarizes the posterior results under the three priors across the six simulation settings. Compared with the prior without repulsion, the affinity prior reduces both redundancy and overestimation, assigning higher posterior probability to the true component count in all six settings. Underestimation remains negligible except in negative binomial regression, where the reduction in overestimation more than offsets the increase in underestimation.
Compared with no repulsion, the calibrated affinity prior more than halves the range of $\E(\Kplus\mid y)$ across the four priors on $K$ in every setting (Table~\ref{tab:post}, last column).
These improvements are accompanied by little change in clustering accuracy and predictive performance, as measured by the ARI and held-out ELPD (Section~\ref{sec:s-devtables}).

The Euclidean and affinity priors yield similar results in most settings, with two notable exceptions. In Poisson regression with $n=50$, both priors yield nearly identical posterior probabilities of redundancy, yet the Euclidean prior substantially increases underestimation. This finding is consistent with the extremely low prior density assigned to the true regression coefficients under Euclidean repulsion (Section~\ref{sec:s-scales}). In negative binomial regression, even when both priors are calibrated to $c=0.85$, the Euclidean prior suppresses redundancy more strongly but leads to greater underestimation and lower recovery probabilities. To further assess the contribution of model-specific calibration, we apply the affinity strength calibrated for the univariate Gaussian location model to negative binomial regression. While this already improves recovery relative to no repulsion, model-specific calibration further reduces redundancy and improves recovery (Section~\ref{sec:s-devtables}). In the Gaussian location model, replacing the squared Hellinger distance with the total variation distance yields nearly identical posterior summaries when calibrated to the same overlap target (Section~\ref{sec:s-tv}).

The effectiveness of overlap calibration depends on the degree of separation between the true components. In a Gaussian mixture with six well-separated components, the default target has little effect on overestimation because additional components can still satisfy the overlap criterion. A stricter target reduces sensitivity to the prior on $K$ in this setting (Section~\ref{sec:s-sweep6}). When the true components are closer together, however, repulsion can increase underestimation (Table~\ref{tab:s-small}). Furthermore, posterior inference remains sensitive to the choice of the base prior $G_0$ even at a fixed overlap target, and the moment prior of \citet{fuquene2019} achieves higher recovery probabilities in some Gaussian mixtures (Table~\ref{tab:s-xx}). These findings suggest that controlling distributional overlap alone may be insufficient to prevent overfitting.

\begin{table}[t]
\centering
\caption{Posterior summaries under the truncated Poisson prior on $K$ and, in the last column, the range of $\E(\Kplus\mid y)$ across the four priors on $K$. Entries are means over $30$ data sets (standard deviations in parentheses). Standard errors are at most $\Num{s8.se.post}$ for the first five numerical columns and $\Num{s8.se.krange}$ for the last. We compare no repulsion (None) with the Euclidean (Euc.) and affinity (Aff.) priors calibrated to $(0.5,0.95)$ or, for rows marked $^{\dagger}$, to $(0.5,0.85)$.}\label{tab:post}
\footnotesize\setlength{\tabcolsep}{2.5pt}
\begin{tabular}{@{}llcccccc@{}}
\toprule
Setting & Prior & $\E(\Kplus\mid y)$ & \shortstack[c]{$\Pr(\Kplus$\\$=K_0\mid y)$} & \shortstack[c]{$\Pr(\Kplus$\\$>K_0\mid y)$} & \shortstack[c]{$\Pr(\Kplus$\\$<K_0\mid y)$} & \shortstack[c]{$\Pr(\OVL_{\max}$\\$>0.5\mid y)$} & \shortstack[c]{Range\\over $p_K$}\\
\midrule
Gaussian location & None & 3.46 (0.21) & 0.63 & 0.37 & 0.00 & 0.29 & 1.93\\
\quad$K_0=3$ & Euc. & 3.16 (0.17) & 0.85 & 0.15 & 0.00 & 0.08 & 0.35\\
\rowcolor[gray]{0.92} & Aff. & 3.20 (0.19) & \Num{xx.pk.k3.poisson.aff} & 0.18 & 0.00 & 0.10 & 0.48\\
\addlinespace
Gaussian, 2 dim. & None & 3.48 (0.17) & 0.62 & 0.38 & 0.00 & 0.33 & 2.07\\
\quad$K_0=3$ & Euc. & 3.13 (0.08) & 0.87 & 0.13 & 0.00 & 0.07 & 0.37\\
\rowcolor[gray]{0.92} & Aff. & 3.11 (0.07) & 0.89 & 0.11 & 0.00 & 0.06 & 0.32\\
\addlinespace
Binomial regression & None & 3.41 (0.29) & 0.66 & 0.34 & 0.00 & 0.27 & 1.33\\
\quad$K_0=3$ & Euc. & 3.18 (0.20) & 0.83 & 0.17 & 0.00 & 0.07 & 0.35\\
\rowcolor[gray]{0.92} & Aff. & 3.20 (0.21) & 0.82 & 0.18 & 0.00 & 0.09 & 0.41\\
\addlinespace
Poisson, $n=600$ & None & 2.03 (0.02) & 0.97 & 0.03 & 0.00 & 0.02 & 0.07\\
\quad$K_0=2$ & Euc. & 2.01 (0.01) & 0.99 & 0.01 & 0.00 & 0.00 & 0.02\\
\rowcolor[gray]{0.92} & Aff. & 2.02 (0.02) & 0.98 & 0.02 & 0.00 & 0.00 & 0.03\\
\addlinespace
Poisson, $n=50$ & None & 2.14 (0.10) & 0.87 & 0.13 & 0.00 & 0.06 & 0.40\\
\quad$K_0=2$ & Euc. & 1.80 (0.43) & 0.67 & 0.06 & 0.27 & 0.02 & 0.19\\
\rowcolor[gray]{0.92} & Aff. & 2.09 (0.07) & 0.92 & 0.08 & 0.00 & 0.02 & 0.16\\
\addlinespace
Negative binomial & None & 3.15 (0.16) & 0.70 & 0.21 & 0.09 & 0.34 & 1.32\\
\quad$K_0=3$ & Euc.$^{\dagger}$ & 2.85 (0.28) & 0.71 & 0.07 & 0.22 & 0.14 & 0.46\\
\rowcolor[gray]{0.92} & Aff. & 2.87 (0.21) & 0.81 & 0.03 & 0.16 & 0.09 & 0.20\\
 & Aff.$^{\dagger}$ & 3.01 (0.16) & 0.79 & 0.11 & 0.10 & 0.22 & 0.51\\
\bottomrule
\end{tabular} {}
\end{table}

\subsection{Varying the overlap target}\label{sec:sim-sweep}\label{sec:merge}

We next investigate how the choice of the overlap target affects posterior inference when the true components overlap substantially. We examine three-component mixtures with one pair overlapping by $0.6$ and a well-separated third component, considering the Gaussian location, Poisson regression and negative binomial regression models (Section~\ref{sec:s-cp}). In all three models, lowering $\OVL^{*}$ below the overlap of the close pair increases the posterior probability of two occupied components. This tendency becomes more pronounced as $c$ increases, with little change in clustering accuracy.

An important question is whether increasing the sample size allows the data to overcome the prior preference for separation when the true overlap exceeds the specified threshold. To investigate this, we consider a mixture of two equally weighted Gaussian components with true overlap $0.13$ and set $\OVL^{*}=0.10$. We compare the calibrated affinity prior with post-hoc merging \citep{baudry2010,melnykov2016}, which merges occupied components whose overlap exceeds the threshold in each posterior draw obtained without repulsion. As shown in Figure~\ref{fig:merge-illust}, the posterior probability of two occupied components under the affinity prior approaches one as the sample size increases, whereas the probability of retaining two groups after post-hoc merging approaches zero. The former result is consistent with Theorem~\ref{prop:posterior}(b) and illustrates how accumulating evidence can overcome the prior preference for separation. Post-hoc merging also leads to greater underestimation than the affinity prior in negative binomial regression (Section~\ref{sec:s-merge}).

\begin{figure}[t]
\centering
\includegraphics[width=0.56\textwidth]{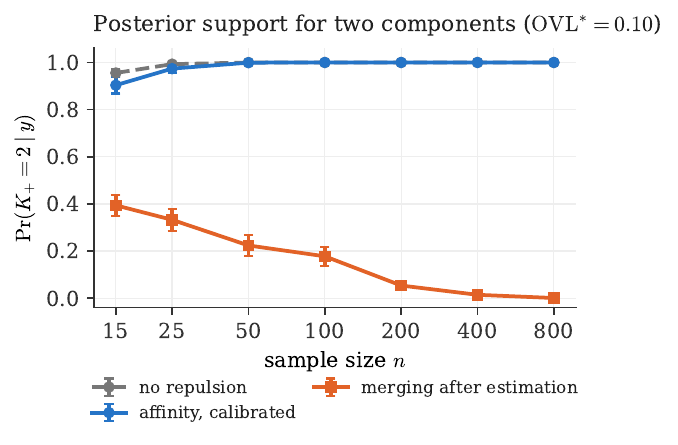}
\caption{Posterior probability of two occupied components with and without repulsion, and of two groups after post-hoc merging. Data come from an equal mixture of $N(-1.5,1)$ and $N(1.5,1)$ with overlap $0.13$. The affinity prior uses $G_0=N(0,4^2)$ and $(\OVL^{*},c)=(0.10,0.95)$, giving $\hat\tau=3.81$. The merging threshold is $0.10$. Curves show means $\pm 1$ standard error over $30$ data sets at each sample size.}\label{fig:merge-illust}
\end{figure}
\section{Application to auditory perception data}\label{sec:ome}\label{sec:ome-model}\label{sec:ome-post}
We illustrate the proposed method using auditory perception data on children with otitis media with effusion (OME), available in the R package \texttt{MASS} \citep{venables2002}. The experiment investigates how the probability of detecting an auditory signal changes with its loudness under two background noise conditions (coherent and incoherent broad-band noise), with no known true number of components $K_0$.

Children can differ considerably in the loudness required to detect a signal and in the frequency with which they miss even relatively loud signals. We use a mixture of psychometric functions to investigate whether these differences can be summarized by a small number of distinct response profiles.

The data consist of $77$ children, each tested under both coherent and incoherent noise. For each child and noise condition, we observe the vector of correct-response counts across tested loudness levels. In the main analysis, we treat the resulting $154$ response profiles as independent observations; preprocessing and sensitivity checks for within-child dependence appear in Section~\ref{sec:s-ome}. At standardized loudness $x$, correct responses out of $m$ trials are modeled as binomial with success probability
\[
\xi(x)=\frac12+\left(\frac12-\lambda\right)\,\mathrm{expit}(b_0+b_1x),
\qquad\lambda=\frac12\,\mathrm{expit}(\zeta),
\]
where $\mathrm{expit}(u)=1/\{1+\exp(-u)\}$ \citep{wichmann2001,prins2012}. The lower asymptote of $1/2$ corresponds to chance performance, while the upper asymptote $1-\lambda$ allows for occasional errors even at high loudness levels; the lapse rate $\lambda$ thus describes the probability of such errors when the signal is sufficiently loud.
We assign independent base priors $b_0\sim N(0,2^2)$, $b_1\sim N(2.5,1.5^2)$ and $\zeta\sim N(-3.5,1)$, which satisfy the condition of Corollary~\ref{cor:aff}. We compute the affinity for each response profile as the product of the binomial affinities across loudness levels (Section~\ref{sec:s-proofs}) and average over the observed designs. The threshold $\OVL^*$ thus corresponds to a minimum Bayes classification accuracy of $1-\OVL^*/2$ for two equally weighted components at the profile level.

When $\lambda$ is small, varying $\zeta$ barely alters the psychometric curve, so the Fisher information along the $\zeta$ direction nearly vanishes (Section~\ref{sec:props}) and distant $\zeta$ values yield nearly identical distributions. This weak sensitivity creates a practical difficulty when specifying repulsion through parameter distance. Including $\zeta$ allows two components to avoid repulsion through differences in lapse rates that have little effect on their response probabilities. Omitting $\zeta$, on the other hand, prevents the prior from recognizing meaningful differences in lapse rates when they occur.
We therefore compare the affinity prior with two Euclidean priors, one including $\zeta$ in the distance and the other omitting it. We seek to calibrate all three priors to the default overlap target. The Euclidean prior based on all three parameters falls short of the target on the calibration grid. Extending the grid yields a strength that meets the target, but the chains fail to mix at that strength. For this prior, we report results at the upper end of the original grid (Table~\ref{tab:ome}).

\begin{figure}[!tb]
\centering
\includegraphics[width=0.95\textwidth]{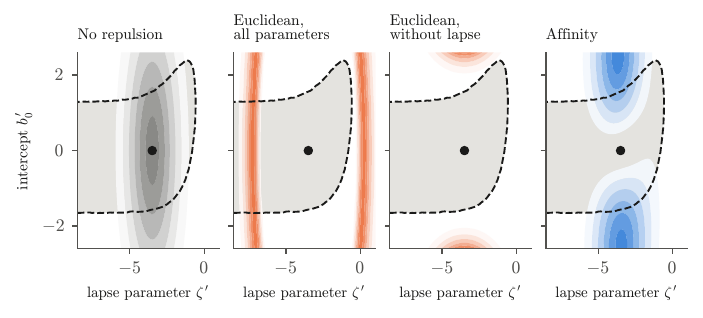}
\caption{OME data. Prior density of a second component relative to its maximum, given a first component (dot) at the base-prior mean, in the $(\zeta',b_0')$ plane ($b_1'=2.5$). Inside the dashed curve, $\OVL>0.5$. The all-parameter Euclidean prior uses $\tau=1000$.}\label{fig:ome}
\end{figure}

Figure~\ref{fig:ome} illustrates why the choice of distance matters. When the Euclidean distance includes $\zeta$, the prior density has two ridges. The left ridge lies inside the region of high overlap, where large differences in $\zeta$ have little effect on the response probabilities. Omitting $\zeta$ removes this ridge but also ignores potentially meaningful differences in lapse rates. The affinity prior assigns low density throughout the region of high overlap while retaining all three parameters.

\begin{figure}[t]
\centering
\includegraphics[width=0.96\textwidth]{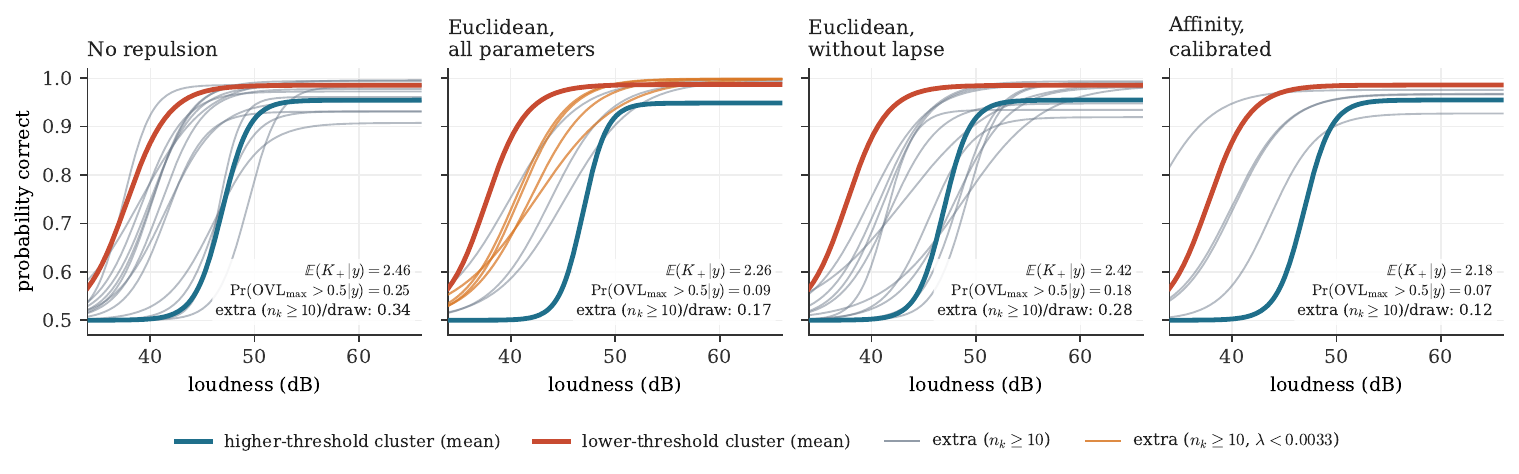}
\caption{OME data. Fitted psychometric curves under the truncated Poisson prior on $K$ across $10$ runs. Thick curves show posterior means of the two dominant occupied components; thin curves show additional occupied components with $n_k\ge10$ across $50$ evenly spaced draws, highlighting tiny lapse rates ($\lambda<0.0033$, orange). The posterior means of $\Kplus$ and redundancy probabilities are from Table~\ref{tab:ome}.}\label{fig:ome-curves}
\end{figure}

Under the Euclidean prior based on all three parameters, nearly two thirds of the additional occupied components have very small lapse rates, whereas such rates are rare under the affinity prior and without repulsion (Figure~\ref{fig:ome-curves}). Omitting $\zeta$ from the Euclidean distance largely avoids these small lapse rates but leaves many overlapping curves. Among the four priors in Table~\ref{tab:ome}, the affinity prior yields the lowest posterior probability of redundancy and the smallest range of $\E(\Kplus\mid y)$ across priors on $K$. The comparison with the full Euclidean prior warrants caution because some chains mixed poorly. The reduction in sensitivity relative to no repulsion persists in every child-level resample and every analysis using one profile per child (Section~\ref{sec:s-omeboot}).

\begin{table}[!tb]
\centering
\caption{OME data. Posterior mean of $\Kplus$ under the four priors on $K$ and its range, mean absolute change from $a=1$ to $0.01$ under the truncated Poisson prior, posterior redundancy probability $\Pr(\OVL_{\max}>0.5\mid y)$ under the truncated Poisson prior, and min--max range over the four priors on $K$ of the ARI between the partition point estimate \citep{dahl2006} and the two noise conditions across all $154$ profiles (means over $10$ runs). $^{\dagger}$Grid maximum $\tau=1000$; $\Num{ome.euc.rhat.bad}$ of $\Num{ome.euc.rhat.n}$ fits had $\hat R(\Kplus)>1.05$ (no other row had $\hat R>1.05$).}\label{tab:ome}
\footnotesize\setlength{\tabcolsep}{1.9pt}
\begin{tabular}{@{}l@{\hspace{9pt}}rcccccccc@{}}
\toprule
& & \multicolumn{4}{c}{$\mathbb{E}(K_+\mid y)$} & & & & \\
\cmidrule(lr){3-6}
Prior & $\tau$ & Pois. & Geom. & BNB & Unif. & range & \shortstack[c]{change\\with $a$} & \shortstack[c]{$\Pr(\mathrm{OVL}_{\max}$\\$>0.5\mid y)$} & \shortstack[c]{ARI with\\noise}\\
\midrule
No repulsion & -- & 2.46 & 3.73 & 2.84 & 3.94 & 1.48 & 0.43 & 0.25 & 0.53--0.58\\
Euclidean, all parameters$^{\dagger}$ & 1000 & 2.26 & 2.73 & 2.38 & 2.81 & 0.55 & -- & 0.09 & 0.54--0.57\\
Euclidean, without lapse & 9.89 & 2.42 & 2.93 & 2.60 & 2.98 & 0.56 & -- & 0.18 & 0.54--0.55\\
Affinity, calibrated & 1.31 & 2.18 & 2.52 & 2.26 & 2.59 & 0.42 & 0.16 & 0.07 & 0.55--0.56\\
\bottomrule
\end{tabular} {}
\end{table}

The estimated partitions show moderate agreement with the noise condition under all priors (Table~\ref{tab:ome}). The comparison is similar when the groups are defined jointly by noise condition and OME status (Section~\ref{sec:s-omek}). Under the affinity prior, the estimated partition consistently identifies two groups with detection thresholds of approximately $47$ and $38$~dB. The group with the higher threshold also has a higher lapse rate and tends to include younger children. Most profiles in this group were recorded under coherent noise, whereas most in the other group were recorded under incoherent noise.
\section{Discussion}\label{sec:disc}

We have proposed a general framework for constructing repulsive priors by specifying the desired degree of overlap between component distributions. This approach provides a common interpretation of repulsion across mixture models while adapting its strength to each model. Our numerical results suggest that controlling distributional overlap can improve inference on the number of occupied components and reduce sensitivity to prior specification. However, controlling overlap does not necessarily prevent overfitting, since additional components may still satisfy the overlap criterion. Conversely, distinct components may exhibit substantial overlap. The choice of the overlap target should therefore reflect the inferential objective, and we recommend examining posterior sensitivity to several plausible targets.

Several directions for future research remain. One is to extend the proposed calibration to control the probability that all pairs of components simultaneously satisfy the overlap criterion. Another is to develop more efficient methods for estimating normalizing constants in larger mixtures and allowing hierarchical modeling of the repulsion strength \citep{cremaschi2025,murray2006}. It would also be of interest to investigate theoretical conditions for posterior consistency of the number of occupied components under repulsive priors \citep{xie2020,song2025}.

\section*{Acknowledgement}
This work is partially supported by JSPS KAKENHI Grant Numbers 24K21420 and 25H00546.

\section*{Supplementary Material}
The Supplementary Material contains proofs of the theoretical results, algorithmic derivations and validation checks, and additional simulation and OME data results.

\FloatBarrier
\medskip

\pdfbookmark[1]{References}{references}
\begingroup
\bibliographystyle{overlap}
\bibliography{references}
\endgroup
\end{referenceunit}

\pagenumbering{arabic}
\onehalfspacing
\pdfbookmark[0]{Supplementary Material}{supplement}
\addtocontents{toc}{\protect\setcounter{tocdepth}{2}}
\setcounter{secnumdepth}{2}
\setcounter{section}{0}
\setcounter{subsection}{0}
\setcounter{equation}{0}
\setcounter{figure}{0}
\setcounter{table}{0}
\setcounter{topnumber}{4}
\setcounter{bottomnumber}{2}
\setcounter{totalnumber}{6}
\renewcommand{\thealgorithm}{S\arabic{algorithm}}
\renewcommand{\thesection}{S\arabic{section}}
\renewcommand{\thesubsection}{\thesection.\arabic{subsection}}
\renewcommand{\theequation}{S\arabic{equation}}
\renewcommand{\thetable}{S\arabic{table}}
\renewcommand{\thefigure}{S\arabic{figure}}
\counterwithin{prp}{section}
\def\theHsection{\thesection}
\def\theHsubsection{\thesubsection}
\def\theHequation{S\arabic{equation}}
\def\theHfigure{S\arabic{figure}}
\def\theHtable{S\arabic{table}}
\def\theHprp{\theHsection.\arabic{prp}}
\let\originalsection\section
\renewcommand{\section}{\FloatBarrier\originalsection}
\begin{center}
{\LARGE\bfseries Supplementary Material for ``Repulsive Priors for Controlling Distributional Overlap in Bayesian Mixture Models"\par}
\medskip
\end{center}
\noindent
This supplement provides proofs, describes and validates the computational methods, and reports additional results from the simulations and the OME analysis. We follow the notation of the main text.

{\singlespacing\fontsize{10.95}{12.25}\selectfont\tableofcontents\par}
\clearpage
\doublespacing
\begin{referenceunit}{supplement-text}
\section{Proofs and closed forms}\label{sec:s-proofs}
This section contains the proofs of the results in Sections~\ref{sec:model} and~\ref{sec:theory} of the main text, together with the closed forms and the arguments for the families studied there.

\subsection{Proofs of \texorpdfstring{Theorem~\ref{thm:calib}}{Theorem 1} and \texorpdfstring{Lemma~\ref{prop:bounds}}{Lemma 1}}\label{sec:s-prop2}
\begin{proof}[Proof of Theorem~\ref{thm:calib}]
Write $N_\tau=\int_{\{\OVL>\OVL^{*}\}}e^{-\tau r}\,dG_0^{2}$ and $D_\tau=\int e^{-\tau r}\,dG_0^{2}$. Then $D_\tau=Z_2(\tau)$ and $1-\kappa(\tau)=N_\tau/D_\tau$. By~(i) and the monotonicity of $r_{\mathrm{lo}}$ and $r_{\mathrm{hi}}$, $r\ge r_{\mathrm{lo}}(\OVL^{*})$ on $\{\OVL>\OVL^{*}\}$ and $r\le r_{\mathrm{hi}}(o_0)$ on $\{\OVL\le o_0\}$, both almost everywhere. Thus $N_\tau\le e^{-\tau r_{\mathrm{lo}}(\OVL^{*})}$ and $D_\tau\ge e^{-\tau r_{\mathrm{hi}}(o_0)}G_0^{2}\{\OVL\le o_0\}$, which is positive by~(iii). Combining these bounds gives \eqref{eq:tailbound} in the main text. Let $\tau_c$ denote the right-hand side of \eqref{eq:taubound}, obtained by equating the upper bound in \eqref{eq:tailbound} to $1-c$ and solving for $\tau$. Thus $\kappa(\tau)\ge c$ for all $\tau\ge\tau_c$, so $\tau^{*}(\OVL^{*},c)\le\tau_c$.
\end{proof}

\begin{proof}[Proof of Lemma~\ref{prop:bounds}]
Write $f$ and $f'$ for the joint component densities $f_{\theta}$ and $f_{\theta'}$ of Section~\ref{sec:aff} of the main text. The lower bound follows from $\min(f,f')\le\sqrt{ff'}$. For the upper bound, $\sqrt{ff'}=\sqrt{\min(f,f')\max(f,f')}$, and the Cauchy--Schwarz inequality gives
\[
A(\theta,\theta')^{2}\le\int\min(f,f')\int\max(f,f')=\OVL(\theta,\theta')\{2-\OVL(\theta,\theta')\},
\]
because $\max(f,f')=f+f'-\min(f,f')$. Both bounds are sharp. For $t\in(0,1)$, the distributions $(t,1-t,0)$ and $(t,0,1-t)$ on three points have $\OVL=A=t$. For $s\in(0,1)$, the distributions $(s,1)/(1+s)$ and $(1,s)/(1+s)$ on two points have $A=2\sqrt{s}/(1+s)$ and $\OVL=2s/(1+s)$ spanning $(0,1)$, attaining the upper bound since $A^{2}=\OVL(2-\OVL)$.
\end{proof}

\subsection{Closed forms and local Fisher geometry of the affinity}\label{sec:s-closed}
Let $\bar\eta=(\eta+\eta')/2$. Taking the geometric mean of two exponential-family densities $p(y\mid x,\theta)=h(y)\exp\{\eta^{\top}T(y)-\psi(\eta)\}$ from Section~\ref{sec:props} of the main text gives $\sqrt{pp'}=h(y)\exp\{\bar\eta^{\top}T(y)-\tfrac12\psi(\eta)-\tfrac12\psi(\eta')\}$. Integrating over $y$ yields the affinity $\exp\{\psi(\bar\eta)-\tfrac12\psi(\eta)-\tfrac12\psi(\eta')\}$ in that section. For a profile with $J$ independent responses, $\sqrt{\prod_j p_j p_j'}=\prod_j\sqrt{p_j p_j'}$, so Fubini's theorem gives the product of the $J$ marginal affinities. Table~\ref{tab:s-closed} summarizes the closed forms.

\begin{table}[t]
\centering
\caption{Closed-form affinities for selected component families. Primes denote parameters of the second component. For the negative binomial distribution, $\xi=\phi/(\phi+\mu)$. For Gaussian regression without component-specific intercepts, $v=(\beta-\beta')^{\top}\Sigma_x(\beta-\beta')$; the affinity is a decreasing function of this squared fitted-value distance \citep{hayashida2025}.}\label{tab:s-closed}
\footnotesize\setlength{\tabcolsep}{3pt}\renewcommand{\arraystretch}{1.2}
\begin{tabular*}{\textwidth}{@{}l@{\extracolsep{\fill}}l@{}}
\toprule
Component distribution & Affinity\\
\midrule
Normal, mean $\mu$, shared covariance $\Sigma$ & $\exp\{-(\mu-\mu')^{\top}\Sigma^{-1}(\mu-\mu')/8\}$\\
Poisson, mean $\mu$ & $\exp\{-(\sqrt{\mu}-\sqrt{\mu'})^{2}/2\}$\\
Binomial, $m$ trials & $\bigl(\sqrt{\xi\xi'}+\sqrt{(1-\xi)(1-\xi')}\bigr)^{m}$\\
Negative binomial, shared dispersion $\phi$ & $\{\sqrt{\xi\xi'}/(1-\sqrt{(1-\xi)(1-\xi')})\}^{\phi}$\\
Gaussian regression, shared variance $\sigma^{2}$, $N(0,\Sigma_x)$ design & $\{1+v/(4\sigma^{2})\}^{-1/2}$\\
\bottomrule
\end{tabular*}
\par\smallskip\raggedright\scriptsize
Note: In the negative binomial regression in Section~\ref{sec:sim} of the main text, dispersion varies across components, so we compute $A$ by truncated summation.
\end{table}

The first four rows of Table~\ref{tab:s-closed} follow directly from the cumulant function $\psi(\eta)$ of each exponential family; for two univariate normal distributions with distinct variances $\sigma^{2},\sigma'^{2}$, completing the square gives $\{2\sigma\sigma'/(\sigma^{2}+\sigma'^{2})\}^{1/2}\exp\{-(\mu-\mu')^{2}/(4\sigma^{2}+4\sigma'^{2})\}$. For Gaussian regression without a component-specific intercept and $x\sim N(0,\Sigma_x)$, let $t=x^{\top}(\beta-\beta')$ and $v=\mathrm{Var}(t)$. Since $t\sim N(0,v)$, we obtain $A=\E\exp\{-t^{2}/(8\sigma^{2})\}=\{1+v/(4\sigma^{2})\}^{-1/2}$ and $\OVL=\E[2\Phi\{-|t|/(2\sigma)\}]=(2/\pi)\arctan\{2\sigma/\sqrt{v}\}$. For normal components with common covariance, $\OVL=2\Phi\{-\|\Sigma^{-1/2}(\mu-\mu')\|/2\}$. For general response vectors, we use the identity $\OVL=\tfrac12\bigl\{\E_{p}[\min\{1,p'(Y)/p(Y)\}]+\E_{p'}[\min\{1,p(Y)/p'(Y)\}]\bigr\}$. We estimate these expectations by Monte Carlo for the OME psychometric model, while for Poisson regression and the finite-support models we evaluate $\OVL$ exactly. For negative binomial regression, we instead sum the probability masses over $y=0,1,\dots$ up to $\min\bigl(60{,}000,\;\lceil\mu_{\max}+40\sqrt{\mu_{\max}+\mu_{\max}^{2}/\phi}\rceil+40\bigr)$, where $\mu_{\max}=\max_x\mu(x)$ is the largest design mean.

\emph{Local Fisher geometry.} To describe the local behavior of the pairwise factor, set $\delta=tu$ for a fixed $u$ with $u^{\top}\bar I(\theta)u>0$, where $\bar I(\theta)=\int I_x(\theta)\,dQ(x)$ is the design-averaged Fisher information. Under differentiability in quadratic mean of $\theta\mapsto f_{\theta}^{1/2}$, as $t\to0$, the expansion in Section~\ref{sec:props} of the main text gives $1-A(\theta,\theta+tu)=\tfrac18\,t^{2}u^{\top}\bar I(\theta)u+o(t^{2})$, so $\{1-A(\theta,\theta+tu)\}^{\tau}=8^{-\tau}|t|^{2\tau}\{u^{\top}\bar I(\theta)u\}^{\tau}\{1+o(1)\}$. For $\tau>0$, the pairwise factor therefore vanishes to order $2\tau$ along directions with positive Fisher information \citep{johnson2010,fuquene2019}. If $u^{\top}\bar I(\theta)u=0$, the same expansion gives $1-A(\theta,\theta+tu)=o(t^2)$, so the factor is $o(|t|^{2\tau})$. In the univariate Gaussian location model, $\hat\tau=\CalTauAffDen$ gives order $1.14$, compared with $2$ for the quadratic moment prior \citep{fuquene2019}.

\subsection{Highly overlapping components at arbitrarily large distances}\label{sec:s-assumption}
We give the arguments for the assumption of Proposition~\ref{prop:fail}(a) of the main text. In each example below, we choose the constants so that both inequalities are strict. By continuity of the overlap and the distance in $(\theta,\theta')$, the set of such pairs contains a nonempty open subset of $\Theta\times\Theta$. Any base prior with positive density there assigns this subset positive probability under $G_0^{2}$.

For negative binomial regression, write $Y\mid U\sim\mathrm{Poisson}(U)$, where $U$ is gamma distributed with mean $\mu$ and variance $\mu^{2}/\phi$. The total variation distance between two Poisson laws with means $\mu_1$ and $\mu_2$ is at most $1-e^{-|\mu_1-\mu_2|}\le|\mu_1-\mu_2|$, because the variable with the larger mean is the sum of the other and an independent Poisson variable. Hence the total variation distance between $\mathrm{NB}(\mu,\phi)$ and $\mathrm{Poisson}(\mu)$ is at most $\E|U-\mu|\le\mu/\sqrt{\phi}$. Let $\bar\mu=\exp(1+x_{\max})$, where $x_{\max}$ is the largest absolute value of a design point. Take two components with the same coefficients satisfying $|b_0|\le1$ and $|b_1|\le1$, so the means are at most $\bar\mu$ at every design point. Choose $\log\phi\in[T,T+1]$ and $\log\phi'>T+1+L\,s_{\phi}$, where $s_{\phi}$ is the standardization scale for $\log\phi$. Their standardized Euclidean distance exceeds $L$. By the triangle inequality, $\OVL_x\ge1-\bar\mu(\phi^{-1/2}+\phi'^{-1/2})>1-2\bar\mu e^{-T/2}$ at every $x$, so the same bound holds for $\OVL$.

For Poisson regression, let $|b_1|,|b_1'|\le1$ and $b_0,b_0'<-T$. The means are strictly less than $\varepsilon=e^{-T+1+x_{\max}}$ at every design point, so $\OVL>1-\varepsilon$. The standardized Euclidean distance is at least $|b_0-b_0'|/s_0$, where $s_0$ is the standardization scale for $b_0$, which exceeds $L$ for $b_0'<b_0-L\,s_0$. For both regression examples, choosing $T$ large enough makes the overlap bound exceed $o_1$ while the standardized separation strictly exceeds $L$.

For the psychometric model, choose $0<\varepsilon<\min\{1/2,(1-o_1)/N_{\max}\}$, where $N_{\max}$ is the maximum total number of trials in a profile, and recall $\lambda(\zeta)=\tfrac12\mathrm{expit}(\zeta)$ from Section~\ref{sec:ome-model} of the main text. For components sharing $(b_0,b_1)$ with lapse rates $\lambda,\lambda'<\varepsilon$, every response probability differs by less than $\varepsilon$, so the total variation distance for a profile with $N$ trials is less than $N\varepsilon$ and $\OVL>1-N_{\max}\varepsilon>o_1$. Meanwhile, $|\zeta-\zeta'|/s_{\zeta}>L$ whenever $\zeta'<\zeta-L\,s_{\zeta}$ and $\zeta<\log\{2\varepsilon/(1-2\varepsilon)\}$, where $s_{\zeta}$ is the standardization scale for $\zeta$.

For normal components with unrestricted scales, first set $\sigma'=\sigma$. Then $\OVL=2\Phi\{-|\mu-\mu'|/(2\sigma)\}$ and $W_2=|\mu-\mu'|$. For $\mu'-\mu\in(\Delta\sigma,2\Delta\sigma)$, we have $\OVL>2\Phi(-\Delta)$ and $W_2>\Delta\sigma$. Choose $\Delta$ small enough that $2\Phi(-\Delta)>o_1$ and $\sigma_0$ large enough that $\Delta\sigma_0>L$, with $\sigma\in(\sigma_0,2\sigma_0)$. Continuity preserves both strict inequalities in a neighborhood of this pair, which receives positive probability by the opening argument.

For Poisson components, consider $W_1$. Take $\mu\in(\mu_0,2\mu_0)$ and $\mu'-\mu\in(\Delta\sqrt{\mu},2\Delta\sqrt{\mu})$. Since $W_1$ is at least the difference of the means, $W_1>\Delta\sqrt{\mu_0}$, and Lemma~\ref{prop:bounds} of the main text with $(\sqrt{\mu'}-\sqrt{\mu})^{2}<\Delta^{2}$ gives $\OVL>1-\sqrt{1-e^{-\Delta^{2}}}$. Choose $\Delta$ small enough that this overlap bound exceeds $o_1$, then choose $\mu_0$ so that $\Delta\sqrt{\mu_0}>L$.

\subsection{Proof of \texorpdfstring{Proposition~\ref{prop:fail}}{Proposition 1} and an impossibility example}\label{sec:s-prop3b}
\begin{proof}[Proof of Proposition~\ref{prop:fail}]
(a) For every $L>0$ there is a set of positive probability on which $r=\omega(d)\le\omega(L)$ and $\OVL\ge o_1$. If $\OVL^{*}\le o_1$, condition~(ii) of Theorem~\ref{thm:calib} and the monotonicity of $r_{\mathrm{lo}}$ imply $r_{\mathrm{lo}}(o_1)\ge r_{\mathrm{lo}}(\OVL^{*})>0$. On the set above, $r_{\mathrm{lo}}(o_1)\le r\le\omega(L)$. Letting $L\to\infty$ contradicts $\omega(L)\to0$.

For~(b) and~(c), write $\Omega_\tau(d)=e^{-\tau\omega(d)}\in[0,1]$, which is nondecreasing in $d$, and for $\tau>0$ let $S_u=\{d\ge0:\Omega_\tau(d)>u\}$ for $u\in(0,1)$. Since $\Omega_\tau$ is nondecreasing, each nonempty $S_u$ is an upper interval of the form $\{d\ge L\}$ or $\{d>L\}$ for some $L\ge0$. By the layer-cake representation $\Omega_\tau(d)=\int_0^1\ind\{\Omega_\tau(d)>u\}\,du$ and Tonelli's theorem, $1-\kappa(\tau)=N_\tau/D_\tau$ with $N_\tau=\int_0^1 G_0^{2}(S_u\cap\{\OVL>\OVL^{*}\})\,du$ and $D_\tau=\int_0^1 G_0^{2}(S_u)\,du$.

(b) Let $\epsilon>0$ and choose $L_{\epsilon}$ such that both conditional probabilities in the assumption are within $\epsilon$ of $p_{\infty}$ for $L\ge L_{\epsilon}$. For $u\ge u_0=\Omega_\tau(L_{\epsilon})$ with $G_0^{2}(S_u)>0$, the set $S_u$ has $L\ge L_{\epsilon}$, so the ratio of the two integrands differs from $p_{\infty}$ by at most $\epsilon$. The interval $(0,u_0)$ contributes at most $u_0=e^{-\tau\omega(L_{\epsilon})}$ to each integral. Choosing $L_1>L_{\epsilon}$ with $\omega(L_1)<\omega(L_{\epsilon})$ gives $D_\tau\ge e^{-\tau\omega(L_1)}G_0^{2}\{d\ge L_1\}$, so $u_0/D_\tau\to0$ as $\tau\to\infty$. Therefore $\limsup_{\tau\to\infty}|N_\tau/D_\tau-p_{\infty}|\le\epsilon$ for every $\epsilon>0$.

(c) For $\tau=0$, $1-\kappa(0)=G_0^{2}\{\OVL>\OVL^{*}\mid d\ge0\}\ge\epsilon$. For $\tau>0$, $D_\tau>0$ because $G_0^{2}\{\omega(d)<\infty\}>0$. By assumption, $G_0^{2}(S_u\cap\{\OVL>\OVL^{*}\})\ge\epsilon\,G_0^{2}(S_u)$ for every $u\in(0,1)$. Integrating over $u\in(0,1)$ as in~(b) gives $N_\tau\ge\epsilon\,D_\tau$. Hence $1-\kappa(\tau)=N_\tau/D_\tau\ge\epsilon$ for every $\tau\ge0$, so $\sup_{\tau\ge0}\kappa(\tau)\le1-\epsilon$.
\end{proof}

\noindent\emph{Concrete impossibility example.} Consider the Poisson mixture family $Y\mid\theta\sim\mathrm{Poisson}(e^{\theta})$ with $\theta\in\R$ and the asymmetric Laplace base prior $G_0$ having density $g_0(\theta)=\tfrac12 e^{\theta}\ind\{\theta<0\}+e^{-2\theta}\ind\{\theta\ge0\}$. Equivalently, draw $\theta$ from the distribution of $-U$ or $V$ with equal probability, where $U\sim\mathrm{Exp}(1)$ and $V\sim\mathrm{Exp}(2)$. Let $d(\theta_1,\theta_2)=|\theta_1-\theta_2|$, $o=\OVL^{*}\in(0,1)$, $a=\min\{1,-\log o\}$ and $T=-\log a\ge0$. If $\theta_1,\theta_2<-T$, then both Poisson means are strictly less than $a$. The common mass at zero therefore gives
\[
\OVL\{\mathrm{Poisson}(\mu_1),\mathrm{Poisson}(\mu_2)\}
\ge\exp\{-\max(\mu_1,\mu_2)\}
>\exp(-a)\ge o.
\]
Let $(U_i,V_i)$, $i=1,2$, be independent copies of $(U,V)$, with $U$ and $V$ independent. Since $T\ge0$, the probability that both $U_1$ and $U_2$ exceed $T$ and differ by at least $L$ is
\[
\Pr(U_1>T,\ U_2>T,\ |U_1-U_2|\ge L)
=2\int_T^{\infty}e^{-u_1}e^{-(u_1+L)}\,du_1
=e^{-2T-L}=a^{2}e^{-L}
\]
for every $L\ge0$. Both parameters are negative with probability $1/4$, so $G_0^{2}\{\OVL>o,\ d\ge L\}\ge\tfrac14 a^{2}e^{-L}$. Conditioning on the signs of $\theta_1$ and $\theta_2$ gives
\[
G_0^{2}\{d\ge L\}
=\frac14 e^{-L}+\frac14 e^{-2L}+\frac12(2e^{-L}-e^{-2L})
=\frac{5e^{-L}-e^{-2L}}{4}.
\]
Thus $G_0^{2}\{\OVL>o\mid d\ge L\}\ge a^{2}/(5-e^{-L})\ge a^{2}/5$. Since $d$ has a continuous distribution, conditioning on $d\ge L$ or $d>L$ gives the same probability. Proposition~\ref{prop:fail}(c) now yields $\sup_{\tau\ge0}\kappa(\tau)\le1-a^{2}/5$ for every nonincreasing distance penalty $\omega(|\theta_1-\theta_2|)$ (including Euclidean penalties $-\log(1-e^{-|\theta_1-\theta_2|^{2}/(2s^{2})})$ for any scale $s>0$). At $o=0.5$, $\sup_{\tau\ge0}\kappa(\tau)\le1-(\log2)^{2}/5\approx0.904$, so $c=0.95$ is unattainable. By contrast, $g_0(\theta)>0$ on all of $\R$, so pairs with $\theta_1\in(0,1)$ and $\theta_2$ sufficiently large have arbitrarily small overlap; hence $G_0^{2}\{\OVL\le o_0\}>0$ for every $o_0>0$, and Corollary~\ref{cor:aff} of the main text guarantees that the affinity prior attains $\kappa(\tau)\to1$ and calibrates to every $(\OVL^{*},c)\in(0,1)^{2}$.

\subsection{Simultaneous overlap control for \texorpdfstring{$K$}{K} components}\label{sec:s-allpairs}
Let $K\ge2$, $M_K=\max_{k<k'}\OVL(\theta_k,\theta_{k'})$, $E_K=\{M_K\le\OVL^{*}\}$ and $F_K=\{M_K\le o_0\}$. Suppose that condition~(i) of Theorem~\ref{thm:calib} of the main text holds and that there is $o_0\in(0,\OVL^{*})$ such that
\[
\binom{K}{2}\,r_{\mathrm{hi}}(o_0)<r_{\mathrm{lo}}(\OVL^{*})<\infty\qquad\text{and}\qquad G_0^{K}(F_K)>0.
\]
Then, for every $\tau\ge0$,
\[
1-\Pi_{\tau,K}(E_K)\le\frac{\exp\bigl[-\tau\{r_{\mathrm{lo}}(\OVL^{*})-\binom{K}{2}r_{\mathrm{hi}}(o_0)\}\bigr]}{G_0^{K}(F_K)},
\]
so that $\Pi_{\tau,K}(E_K)\to1$ as $\tau\to\infty$. For $K=2$ the conditions are (ii) and (iii) of Theorem~\ref{thm:calib}.

\begin{proof}
Apply the proof of Theorem~\ref{thm:calib} to the total penalty $R=\sum_{k<k'}r(\theta_k,\theta_{k'})$, with $N_\tau=\int_{E_K^{c}}e^{-\tau R}\,dG_0^{K}$ and $D_\tau=\int e^{-\tau R}\,dG_0^{K}=Z_K(\tau)$. On $E_K^{c}$, at least one pair violates the threshold and $r\ge0$ for every pair, so $R\ge r_{\mathrm{lo}}(\OVL^{*})$ almost everywhere and $N_\tau\le e^{-\tau r_{\mathrm{lo}}(\OVL^{*})}$. On $F_K$, every pair satisfies the stricter bound, so $R\le\binom{K}{2}r_{\mathrm{hi}}(o_0)$ almost everywhere and $D_\tau\ge e^{-\tau\binom{K}{2}r_{\mathrm{hi}}(o_0)}G_0^{K}(F_K)>0$. Taking the ratio $N_\tau/D_\tau$ gives the claim.
\end{proof}

For the affinity, $r_{\mathrm{hi}}(o)=-\log\{1-\sqrt{o(2-o)}\}\to0$ as $o\to0$. For each fixed $K$ and $\OVL^{*}\in(0,1)$, sufficiently small $o_0$ satisfies the displayed penalty inequality, and $G_0^{K}(F_K)>0$ holds if the base prior assigns positive probability to $K$ components whose pairwise overlaps are all at most $o_0$. For $\OVL^{*}=0.5$ and $K=8$, this sufficient condition requires $o_0<\Num{allpairs.o0.k8}$. For each fixed $K$ satisfying these conditions, a sufficiently large finite strength thus achieves any prescribed simultaneous separation probability below one.

\subsection{Proofs of \texorpdfstring{Theorem~\ref{prop:posterior}}{Theorem 2} and \texorpdfstring{Corollary~\ref{cor:post-aff}}{Corollary 2}}\label{sec:s-posterior}
\begin{proof}[Proof of Theorem~\ref{prop:posterior}]
Write $L_n(f)=\prod_{i=1}^{n}f(U_i)$ and let
\[
D_n=\sum_{k=1}^{\Kmax}p_K(k)\int\frac{L_n(f)}{L_n(f_0)}\,d\tilde\Pi_{\tau,k}(w,\theta)
\]
be the marginal likelihood under model~\eqref{eq:model} of the main text with prior $\Pi_{\tau}$, divided by $L_n(f_0)$.

\emph{Step 1. Kullback--Leibler support of $\Pi_{\tau}$.} By~(i), there exist a product neighborhood $U=\prod_{j=1}^{K_0}U_j$ of $\theta_{0,1:K_0}$ and a constant $c_1>0$ such that $\psi_{\tau,K_0}(\theta_{1:K_0})\ge c_1$ on $U$ (with $c_1=1$ if $K_0=1$). Hence, for every $\epsilon>0$,
\[
\Pi_{\tau}\{\mathrm{KL}(f_0\|f)<\epsilon\}
\ge p_K(K_0)\,\frac{c_1}{Z_{K_0}(\tau)}\,\tilde\Pi_{0,K_0}\bigl\{\theta\in U,\ \mathrm{KL}(f_0\|f_{K_0,w,\theta})<\epsilon\bigr\}>0.
\]
This KL support condition implies that, for every $\epsilon>0$,
\[
D_n\ge p_K(K_0)\int\frac{L_n(f)}{L_n(f_0)}\,d\tilde\Pi_{\tau,K_0}\ge e^{-n\epsilon}
\]
eventually, $P_0^{\infty}$-almost surely \citep[Chapter~6]{ghosal2017}.

\emph{Step 2. Posterior concentration and the lower tail of $K$.} Because $0\le\psi_{\tau,k}\le1$, we have $\tilde\Pi_{\tau,k}(B)\le Z_k(\tau)^{-1}\tilde\Pi_{0,k}(B)$ for every $k\in\{1,\dots,\Kmax\}$ and every measurable set $B$. With $C_{\tau}=\max_{1\le k\le\Kmax}Z_k(\tau)^{-1}<\infty$, condition~(ii) gives $\Pi_{\tau}(\mathcal{F}_n^{c})\le C_{\tau}\Pi_0(\mathcal{F}_n^{c})\le C_{\tau}e^{-c_0n}$. Combining Step~1 with the Hellinger covering bound in~(ii), we apply Theorem~6.23 of \citet{ghosal2017} to obtain that for every $\eta>0$ there exists $c(\eta)>0$ such that $\Pi_{\tau}\{H(f,f_0)>\eta\mid U_{1:n}\}\le e^{-c(\eta)n}$ eventually, $P_0^{\infty}$-almost surely, proving~(a) \citep[see also][]{barron1999}. If $K_0=1$, both lower-tail probabilities in~(b) are zero since $K\ge\Kplus\ge1$; henceforth assume $K_0\ge2$. Since $\{K<K_0\}\subset\{H(f,f_0)\ge\eta_0\}$ by~(iii), taking $\eta=\eta_0/2$ yields $\Pr(K<K_0\mid U_{1:n})\le e^{-c(\eta_0/2)n}\to0$, $P_0^{\infty}$-almost surely.

\emph{Step 3. The lower tail of $\Kplus$.} Fix $k\in\{1,\dots,\Kmax\}$. Given $(K=k,w,\theta,U_{1:n})$, the allocations $z_1,\dots,z_n$ are conditionally independent with $\Pr(z_i=j\mid K=k,w,\theta,U_i)=w_jf_{\theta_j}(U_i)/f_{k,w,\theta}(U_i)$. If $\Kplus<K_0$, all allocations lie in some nonempty $S\subseteq\{1,\dots,k\}$ with $m=|S|<K_0$. For each such $S$, define $w_S=\sum_{j\in S}w_j\le1$ and the $m$-component mixture $\tilde f_S=\sum_{j\in S}(w_j/w_S)f_{\theta_j}\in\mathcal{M}_m$. Then
\[
\Pr(z_{1:n}\in S^n\mid K=k,w,\theta,U_{1:n})\,L_n(f_{k,w,\theta})
=\prod_{i=1}^{n}\bigl\{w_S\tilde f_S(U_i)\bigr\}
=w_S^{n}L_n(\tilde f_S)\le L_n(\tilde f_S).
\]
Under the symmetric Dirichlet prior on $w$, the normalized subvector $\tilde w_S=(w_j/w_S)_{j\in S}$ follows $\Dir(a,\dots,a)$ on the $(m-1)$-simplex. Since $0\le\psi_{\tau,k}(\theta_{1:k})\le1$, integrating over the parameters outside $S$ bounds the marginal density of $\theta_S=(\theta_j)_{j\in S}$ under $\Pi_{\tau,k}$ by $Z_k(\tau)^{-1}\prod_{j\in S}g_0(\theta_j)$. Consequently,
\[
\int\frac{L_n(\tilde f_S)}{L_n(f_0)}\,d\tilde\Pi_{\tau,k}(w,\theta)
\le\frac{1}{Z_k(\tau)}\int_{\mathcal{M}_m}\frac{L_n(\tilde f)}{L_n(f_0)}\,d\tilde\Pi_{0,m}(\tilde w,\tilde\theta).
\]
For each $k$, bound the sum over at most $2^{k}$ subsets by $2^{k}$ times the largest integral. Averaging over $k$ and dividing by $D_n$ gives
\[
\Pr(\Kplus<K_0\mid U_{1:n})
\le\frac{1}{D_n}\sum_{k=1}^{\Kmax}\frac{p_K(k)2^{k}}{Z_k(\tau)}
\max_{1\le m<K_0}\int_{\mathcal{M}_m}\frac{L_n(\tilde f)}{L_n(f_0)}\,d\tilde\Pi_{0,m}(\tilde w,\tilde\theta).
\]
By~(ii) and~(iii), for each $m<K_0$ there exist tests $\phi_{n,m}$ and a constant $c_2>0$ such that $\E_0(\phi_{n,m})\le e^{-c_2n}$ and $\sup_{\tilde f\in\mathcal{F}_n\cap\mathcal{M}_m}\E_{\tilde f}(1-\phi_{n,m})\le e^{-c_2n}$ \citep[Proposition~D.8 and Theorem~D.5]{ghosal2017}. By Fubini's theorem,
\[
\E_0\!\left[(1-\phi_{n,m})\int_{\mathcal{M}_m}\frac{L_n(\tilde f)}{L_n(f_0)}\,d\tilde\Pi_{0,m}\right]
\le e^{-c_2n}+\tilde\Pi_{0,m}(\mathcal{F}_n^{c})
\le e^{-c_2n}+\frac{e^{-c_0n}}{p_K(m)}.
\]
Markov's inequality and the Borel--Cantelli lemma give an eventual exponential bound for each integral. Since there are finitely many $m<K_0$, the bound also holds for their maximum. Applying Step~1 with $\epsilon<\tfrac12\min(c_0,c_2)$ yields $\Pr(\Kplus<K_0\mid U_{1:n})\le e^{-c_3n}\to0$, $P_0^{\infty}$-almost surely, for some $c_3>0$, completing~(b).
\end{proof}

\begin{proof}[Proof of Corollary~\ref{cor:post-aff}]
For the affinity prior with fixed design measure $Q_R$, $\psi_{\tau,k}(\theta_{1:k})=\prod_{1\le j<j'\le k}\{1-A_{Q_R}(\theta_j,\theta_{j'})\}^{\tau}\in[0,1]$. Define $H_{Q_R}(\theta,\theta')=\{1-A_{Q_R}(\theta,\theta')\}^{1/2}$, the root mean square Hellinger distance under $Q_R$. If $K_0\ge2$, then $H_{Q_R}(\theta_{0j},\theta_{0j'})>0$ for all $j\ne j'$. By continuity at each $\theta_{0j}$ in $H_{Q_R}$ and the triangle inequality, there exist neighborhoods $U_j$ of $\theta_{0j}$ ($j=1,\dots,K_0$) and $c_0'>0$ such that $1-A_{Q_R}(\theta,\theta')=H_{Q_R}^{2}(\theta,\theta')\ge c_0'$ whenever $\theta\in U_j$ and $\theta'\in U_{j'}$ with $j\ne j'$. Setting $c_1=(c_0')^{\tau\binom{K_0}{2}}>0$ gives $\psi_{\tau,K_0}\ge c_1$ on $U=\prod_{j=1}^{K_0}U_j$. This verifies condition~(i) of Theorem~\ref{prop:posterior}. Steps~2 and~3 apply unchanged because $\psi_{\tau,k}\in[0,1]$ and $Z_k(\tau)>0$.
\end{proof}
\section{Details of calibration and the sampler}\label{sec:s-sampler}
Algorithm~\ref{alg:s-cal} describes calibration. Algorithm~\ref{alg:s-mcmc} gives one sweep of the posterior sampler introduced in Section~\ref{sec:algo} of the main text. We also derive its dimension-changing acceptance ratios, specify implementation and tuning settings, and bound the effect of estimating $Z_K$ on the posterior.

\begin{algorithm}[t]
\small
\caption{Overlap calibration by self-normalized importance sampling}\label{alg:s-cal}
\begin{algorithmic}[1]
\Require component family and design measure $Q$, base prior $G_0$, level $\OVL^{*}$, probability $c$, sample sizes $M,M_{\mathrm{val}}$, grid $0=\tau_{(0)}<\tau_{(1)}<\dots<\tau_{(h_{\max})}$.
\State \textbf{Prior draws.} Draw $M$ independent pairs $(\theta_j,\theta'_j)\sim G_0^{2}$. For each pair, compute $A_j=A(\theta_j,\theta_j')$, $O_j=\OVL(\theta_j,\theta_j')$ and $I_j=\ind\{O_j\le\OVL^{*}\}$ (see Section~\ref{sec:s-omedetails} when $\OVL$ is estimated by Monte Carlo).
\State \textbf{Self-normalized importance sampling.} For each $\tau_{(h)}$, let $v_j=(1-A_j)^{\tau_{(h)}}$ and $\hat\kappa(\tau_{(h)})=\sum_jv_jI_j/\sum_jv_j$. Compute the estimated variance $\widehat{\mathrm{Var}}\{\hat\kappa(\tau_{(h)})\}=\sum_j v_j^{2}\{I_j-\hat\kappa(\tau_{(h)})\}^{2}/(\sum_jv_j)^{2}$ and the approximate pointwise one-sided $95\%$ lower confidence bound $L(\tau_{(h)})=\hat\kappa(\tau_{(h)})-1.645\,[\widehat{\mathrm{Var}}\{\hat\kappa(\tau_{(h)})\}]^{1/2}$.
\State \textbf{Candidate selection.} Select the smallest grid value $\tau_{(h)}$ with $L(\tau_{(h)})\ge c$ as the candidate $\hat\tau$. If none exists, return $\tau_{(h_{\max})}$ and flag \texttt{calibration failed}.
\State \textbf{Validation.} Using a second, independent sample of $M_{\mathrm{val}}$ pairs from $G_0^{2}$, evaluate the validated lower bound $L_{\mathrm{val}}$ as in Step~2 at the candidate $\hat\tau$ and successively larger grid values. Return the first grid value with $L_{\mathrm{val}}\ge c$; if none qualifies, return $\tau_{(h_{\max})}$ and flag \texttt{calibration failed}.
\end{algorithmic}
\end{algorithm}

\begin{algorithm}[t]
\small
\caption{One sweep of the posterior sampler for the affinity repulsive prior}\label{alg:s-mcmc}
\begin{algorithmic}[1]
\Require state $(K,w,\theta_{1:K},z_{1:n})$, strength $\tau$, table $\hat Z_{1:\Kmax}$, concentration $a$.
\State \textbf{Allocations (exact).} For $i=1,\dots,n$, draw $z_i$ from $\Pr(z_i=k\mid\cdot)\propto w_kp(y_i\mid x_i,\theta_k)$.
\State \textbf{Weights (exact).} Draw $w\mid z\sim\Dir(a+n_1,\dots,a+n_K)$.
\State \textbf{Parameters (MH).} In uniformly random order over $k$, propose $\theta_k^{\star}=\theta_k+\varepsilon$ with $\varepsilon\sim N(0,s^{2}\mathrm{diag}(\nu_1^{2},\dots,\nu_q^{2}))$. Let $h_k(\theta)=g_0(\theta)\prod_{i:z_i=k}p(y_i\mid x_i,\theta)\prod_{k'\ne k}\{1-A(\theta,\theta_{k'})\}^{\tau}$ and accept with probability $\min\{1,h_k(\theta_k^{\star})/h_k(\theta_k)\}$.
\State \textbf{Birth or death of an empty component (MH).} Choose birth or death with equal probability; if the selected move is unavailable, skip this step. For a birth ($K<\Kmax$), draw $\theta^{\star}\sim g_0$ and $w^{\star}\sim\mathrm{Beta}(1,K)$, rescale existing weights by $1-w^{\star}$, append $(w^{\star},\theta^{\star})$, and accept with probability $\min(1,R_{\rm b})$ using~\eqref{eq:s-birth}. For a death ($K>1$ and an empty component exists), propose removing a uniformly chosen empty component and renormalizing the remaining weights, and accept with probability $\min(1,1/R_{\rm b}')$, where $R_{\rm b}'$ is the reverse birth ratio.
\State \textbf{Split or merge (MH).} Choose split or merge with equal probability; if the selected move is unavailable, skip this step. For a split ($K<\Kmax$), pick a component $j$ uniformly, draw $u\sim\mathrm{Beta}(2,2)$ and $\Delta\sim N(0,I_q)$, form weights $(uw_j,(1-u)w_j)$ and parameters $(\theta_j+(1-u)\Delta,\theta_j-u\Delta)$, and for each $i$ assigned to $j$ independently sample a new label $h\in\{1,2\}$ with probability proportional to $w_h p(y_i\mid x_i,\theta_h)$. For a merge ($K>1$), propose combining a uniformly chosen pair by summing weights and weight-averaging parameters. Accept a split with probability $\min(1,R_{\rm split})$ and a merge with probability $\min(1,1/R_{\rm split})$, evaluating $R_{\rm split}$ for the reverse split in the latter case (Section~\ref{sec:s-split}).
\end{algorithmic}
\end{algorithm}

\subsection{Birth and death of an empty component}\label{sec:s-birth}
We target unordered component configurations, although the state $(K,w,\theta_{1:K},z_{1:n})$ is stored as an ordered list. Because Step~3 updates components in a uniformly random order and the other moves choose components uniformly, the chain of unordered configurations is Markovian. The density of an ordered state under model~\eqref{eq:model} of the main text is
\[
p_K(K)\,\mathrm{Dirichlet}(w;a,\dots,a)\,\pi_{\tau,K}(\theta_{1:K})\prod_{i=1}^{n}w_{z_i}\,p(y_i\mid x_i,\theta_{z_i}),
\]
which is invariant under relabeling, so the density of the unordered configuration is $K!$ times this value. A move from $K$ to $K+1$ components therefore introduces the ordering factor $(K+1)!/K!=K+1$.

In Step~4, the birth proposal draws $\theta^{\star}\sim g_0$ and $w^{\star}\sim\mathrm{Beta}(1,K)$ with density $g_0(\theta^{\star})K(1-w^{\star})^{K-1}$, forming $w'=((1-w^{\star})w,\,w^{\star})$ and $\theta'=(\theta_{1:K},\theta^{\star})$ with no observation allocated to the new component. The reverse death selects one of the $K_{\mathrm{e}}+1$ empty components uniformly, where $K_{\mathrm{e}}=K-\Kplus$ before the birth. The weight transformation $(w,w^{\star})\mapsto w'$ has absolute Jacobian determinant $(1-w^{\star})^{K-1}$. With $\hat Z$ in place of $Z$, the ratio of ordered-state densities is
\begin{equation*}
\begin{split}
&\frac{p_K(K+1)}{p_K(K)}\cdot\frac{\Gamma\{(K+1)a\}}{\Gamma(Ka)\Gamma(a)}(w^{\star})^{a-1}(1-w^{\star})^{K(a-1)}\cdot(1-w^{\star})^{n}\\
&\qquad\times g_0(\theta^{\star})\prod_{k=1}^{K}\{1-A(\theta_k,\theta^{\star})\}^{\tau}\,\frac{\hat Z_K}{\hat Z_{K+1}},
\end{split}
\end{equation*}
where $(1-w^{\star})^{n}=\prod_iw'_{z_i}/w_{z_i}$. Multiplying the density ratio, the proposal ratio $\{1/(K_{\mathrm{e}}+1)\}/\{g_0(\theta^{\star})K(1-w^{\star})^{K-1}\}$, the Jacobian $(1-w^{\star})^{K-1}$ and the ordering factor $K+1$ gives
\begin{equation}\label{eq:s-birth}
\begin{split}
R_{\rm b}={}&\frac{p_K(K+1)}{p_K(K)}\,\frac{\hat Z_K}{\hat Z_{K+1}}\prod_{k=1}^{K}\{1-A(\theta_k,\theta^{\star})\}^{\tau}\\
&\times\frac{K+1}{K(K_{\mathrm{e}}+1)}\,\frac{\Gamma\{(K+1)a\}}{\Gamma(Ka)\Gamma(a)}\,(w^{\star})^{a-1}(1-w^{\star})^{n+K(a-1)}.
\end{split}
\end{equation}

\subsection{Split and merge}\label{sec:s-split}
For a split in Step~5, label the two new components locally as $1$ and $2$, with weights $w_1=uw_j$, $w_2=(1-u)w_j$ and parameters $\theta_1=\theta_j+(1-u)\Delta$, $\theta_2=\theta_j-u\Delta$. Let $I_j=\{i:z_i=j\}$ and let $P_{\rm alloc}$ denote the probability of the proposed reassignment $z^{\star}_i\in\{1,2\}$ for $i\in I_j$. The map $(\theta_j,\Delta,w_j,u)\mapsto(\theta_1,\theta_2,w_1,w_2)$ has absolute Jacobian determinant $w_j$. A merge chooses a pair uniformly, replaces it by one component with weight $w_1+w_2$ and parameter $(w_1\theta_1+w_2\theta_2)/(w_1+w_2)$, and assigns all observations of the pair to the new component; its reverse split has $u=w_1/(w_1+w_2)$ and $\Delta=\theta_1-\theta_2$. The acceptance ratio of the split is
\begin{equation*}
\begin{split}
R_{\rm split}={}&\frac{\prod_{i\in I_j}w_{z^{\star}_i}p(y_i\mid x_i,\theta_{z^{\star}_i})}{\prod_{i\in I_j}w_jp(y_i\mid x_i,\theta_j)}\cdot\frac{\Gamma\{(K+1)a\}}{\Gamma(Ka)\Gamma(a)}\Bigl(\frac{w_1w_2}{w_j}\Bigr)^{a-1}\\
&\times\frac{g_0(\theta_1)g_0(\theta_2)}{g_0(\theta_j)}\cdot\frac{p_K(K+1)}{p_K(K)}\cdot\frac{\hat Z_K}{\hat Z_{K+1}}\cdot\frac{\prod_{k<k'}\{1-A(\theta'_k,\theta'_{k'})\}^{\tau}}{\prod_{k<k'}\{1-A(\theta_k,\theta_{k'})\}^{\tau}}\\
&\times\frac{w_j}{\mathrm{Beta}(u;2,2)\,N(\Delta;0,I_q)\,P_{\rm alloc}},
\end{split}
\end{equation*}
where $\theta'$ is the configuration after the split. The ordering factor is $K+1$. Since $(u,\Delta)$ and $(1-u,-\Delta)$ yield the same unordered pair, the net factor is $(K+1)/2$, which cancels the proposal selection ratio $K/\binom{K+1}{2}=2/(K+1)$.

\subsection{Initialization, tuning, run lengths and comparator samplers}\label{sec:s-init}\label{sec:s-dyn}
All computations used Python~\PyVer{} with NumPy~\NumpyVer{} and SciPy~\ScipyVer{}, with one core per fit. Calibration evaluated $\hat\kappa$ at $\tau=0$ and at $400$ logarithmically spaced values from $0.01$ to $1000$, using $200{,}000$ prior pairs each for calibration and validation ($60{,}000$ each for OME). Each chain started from $K=3$ components drawn from $g_0$ with equal weights and random allocations. Unless otherwise stated, we ran four chains of $20{,}000$ sweeps each, discarded the first $5{,}000$ sweeps, and retained every tenth subsequent draw ($1{,}500$ draws per chain); whenever chain lengths were multiplied, burn-in and thinning were scaled proportionally. During burn-in, we updated $s$ every $50$ sweeps by multiplying it by $\exp\{(\bar\alpha-0.35)/2\}$, where $\bar\alpha$ is the acceptance rate over the preceding $50$ sweeps, and held $s$ fixed thereafter. Relative step sizes $\nu$ were $0.25$ (Gaussian 1D), $(0.25,0.25)$ (Gaussian 2D), $(0.08,0.08)$ (Poisson), $(0.10,0.10)$ (binomial), $(0.08,0.08,0.15)$ (negative binomial), and $(0.15,0.15,0.15)$ (psychometric). For negative binomial regression, the initial chain lengths were $80{,}000$ sweeps for no repulsion, fixed-strength priors, small-$a$ and dynamic MFM, $160{,}000$ sweeps for calibrated affinity ($c=0.95,0.85$), and $320{,}000$ sweeps for calibrated Euclidean ($c=0.85$) and sparse finite mixtures; extensions for non-converged fits are described in Section~\ref{sec:s-devconv}. One fit took $\TimeDenNone$ minutes in the Gaussian location model and $\approx\TimeNbAffCalMin$ minutes for calibrated affinity in negative binomial regression.

For the comparator methods in Section~\ref{sec:s-asweep}, the sparse finite mixture fixes $K=\Kmax$ and uses Steps~1--3 of Algorithm~\ref{alg:s-mcmc} with $\tau=0$ and $a=e_0$; we set $e_0=0.01$ and also consider $e_0\sim\mathrm{Gamma}(1,160)$ \citep{fruhwirth2019}. The dynamic MFM \citep{fruhwirth2021} sets $\gamma_K=\alpha/K$ with $\alpha\sim F(6,3)$. In each sweep, after integrating out $w$, we update $t=\log\alpha$ by two sequential random-walk Metropolis steps with scales $0.3$ and $1$ targeting $p(e^{t}\mid K,z)e^{t}$ (the Dirichlet--multinomial marginal times the prior and Jacobian) before drawing $w\mid(\alpha,K,z)$. For moves between $K$ and $K+1$, we evaluate the Dirichlet densities with concentrations $\alpha/K$ and $\alpha/(K+1)$, respectively, reusing the same $\hat Z_K$ tables.

\subsection{Effect of estimating \texorpdfstring{$Z_K$}{Z\_K} on the posterior}\label{sec:s-prop5}
\begin{prp}\label{prop:s-table}
Fix positive numbers $\hat Z_1,\dots,\hat Z_{\Kmax}$. Define $\hat p_K(k)\propto p_K(k)Z_k(\tau)/\hat Z_k$, and let $\hat\pi$ be the corresponding posterior under model~\eqref{eq:model} of the main text. After burn-in, Algorithm~\ref{alg:s-mcmc} with fixed $s$ leaves $\hat\pi$ invariant. If the chain is irreducible, $\hat\pi$ is its unique invariant distribution. Let $\delta$ be half the range of $\log\{Z_K(\tau)/\hat Z_K\}$ over $K=1,\dots,\Kmax$. Then $|\hat\pi(B)-\pi(B)|\le\tanh(\delta/2)$ for every event $B$, where $\pi$ is the posterior of~\eqref{eq:model}.
\end{prp}
\begin{proof}
Since $\hat\pi\propto\pi\,Z_K(\tau)/\hat Z_K$, the within-model conditionals are unchanged, so Steps~1--3 preserve $\hat\pi$. The ratios in Steps~4 and~5 are precisely the Metropolis--Hastings ratios for $\hat\pi$, so these steps also preserve it. The density of $\hat\pi$ with respect to $\pi$ is $\Xi(K)/\bar\Xi$ with $\Xi(K)=Z_K(\tau)/\hat Z_K$ and $\bar\Xi=\E_{\pi}\Xi(K)$. If $\delta=0$, then $\Xi$ is constant and $\hat\pi=\pi$. Otherwise, rescale $\Xi$ by a positive constant so that its minimum and maximum are $\alpha_0=e^{-\delta}$ and $\beta_0=e^{\delta}$; this leaves $\Xi/\bar\Xi$ unchanged. For any event $B$, $|\hat\pi(B)-\pi(B)|$ is at most the total variation distance $\E_{\pi}(\Xi-\bar\Xi)_{+}/\bar\Xi$. With $\upsilon=\pi(\Xi>\bar\Xi)$, we have $\E_{\pi}(\Xi-\bar\Xi)_{+}\le(\beta_0-\bar\Xi)\upsilon$, and since $\E_{\pi}(\Xi-\bar\Xi)_{+}=\E_{\pi}(\bar\Xi-\Xi)_{+}$, it is also at most $(\bar\Xi-\alpha_0)(1-\upsilon)$. The first bound increases with $\upsilon$ and the second decreases; their minimum is largest where they coincide, at $\upsilon=(\bar\Xi-\alpha_0)/(\beta_0-\alpha_0)$, giving $(\beta_0-\bar\Xi)(\bar\Xi-\alpha_0)/(\beta_0-\alpha_0)$. Dividing by $\bar\Xi$ and maximizing over $\bar\Xi\in[\alpha_0,\beta_0]$ gives $(\sqrt{\beta_0}-\sqrt{\alpha_0})/(\sqrt{\beta_0}+\sqrt{\alpha_0})=\tanh(\delta/2)$.
\end{proof}

The bound is smaller than the bound $e^{2\delta'}-1$ of \citet{hayashida2025} for the same table, where $\delta'$ is the largest absolute error of $\log\hat Z_K$, because $\delta\le\delta'$ and $\tanh(\delta/2)\le\delta/2<e^{2\delta'}-1$. Section~\ref{sec:s-recovery} estimates $\delta$ from prior-only runs of the sampler. {}
\section{Normalizing constants and checks of the sampler}\label{sec:s-zk}
This section describes how the tables of $Z_K$ are computed and checks the posterior sampler without data and on small data sets.

\subsection{The flat-histogram run}\label{sec:s-flat}\label{sec:s-zktables}
Algorithm~\ref{alg:s-zk} estimates $\log Z_K(\tau)$ using a prior-only chain on $(K,\theta_{1:K})$ with equal baseline weights for $K=1,\dots,\Kmax$. Let $\rho$ denote the similarity used in the pairwise factor, with $\rho=A$ for the affinity prior. The random-walk scale is tuned to an acceptance rate of $0.3$ in a preliminary phase, and a birth is accepted with probability $\min\{1,\prod_{k\le K}(1-\rho(\theta_k,\theta^{\star}))^{\tau}\,e^{\ell_K-\ell_{K+1}}\}$. The moves are implemented separately from those of the posterior sampler, so that the checks in Section~\ref{sec:s-recovery} do not depend on the same code. With $\ell$ fixed, the stationary mass at $K$ is proportional to $Z_K(\tau)e^{-\ell_K}$. The empirical frequency $f^{(t)}_K$ estimates this mass, which motivates the update in Step~4. We used $L_1=2\times10^{5}$ sweeps in the first phase, $\chi_0=0.5$, and $P=6$ passes of $L_2=2.5\times10^{5}$ sweeps. We report the sample standard deviation across passes $2$ through $P$ divided by $\sqrt{P-1}$ as a Monte Carlo error estimate; this may understate uncertainty because the passes are consecutive parts of one chain. The runs took $\Num{zk.min}$ to $\Num{zk.max}$ minutes on one core, and $\TimeZkNbLo$ to $\TimeZkNb$ hours for the affinity prior in negative binomial regression.

\begin{algorithm}[t]
\small
\caption{Estimating $\log Z_K(\tau)$ with a flat-histogram sampler}\label{alg:s-zk}
\begin{algorithmic}[1]
\Require component family, base prior $G_0$ with density $g_0$, strength $\tau$, $\Kmax$, and constants $\chi_0$, $L_1$, $P$, $L_2$.
\State \textbf{Start.} For $K=1,\dots,\Kmax$ set $\ell_K=0$, and set $\chi=\chi_0$.
\State \textbf{Moves.} One sweep of a prior-only chain over $(K,\theta_{1:K})$ updates each component by a random-walk step and proposes a birth or a death. A birth appends a draw from $g_0$, a death removes the last component, and the acceptance ratios contain $e^{\ell_K-\ell_{K\pm1}}$.
\State \textbf{First phase.} Run $L_1$ sweeps. At each visit to $K$, increase $\ell_K$ by $\chi$. Halve $\chi$ when each visit frequency lies between $0.5/\Kmax$ and $1.5/\Kmax$.
\State \textbf{Passes.} In pass $t=1,\dots,P$, hold $\ell$ fixed for $L_2$ sweeps and record the visit frequencies $f^{(t)}_K$. Set $b_K=\ell_K+\log\max(f^{(t)}_K,10^{-6})$ and $\ell^{(t)}_K=b_K-b_1$. Replace $\ell$ by the mean of the first $t$ normalized tables.
\State \textbf{Table.} Return $\log\hat Z_K$ as the mean of $\ell^{(t)}_K$ over passes $t=2,\dots,P$, together with the sample standard deviation across those passes divided by $\sqrt{P-1}$.
\end{algorithmic}
\end{algorithm}

For the Gaussian location model with $\tau=\CalTauAffDen$, the table differed from the logarithm of a direct Monte Carlo average of $\prod_{k<k'}\{1-A(\theta_k,\theta_{k'})\}^{\tau}$ over $10^{5}$ draws from the base prior by at most $\ZkPlainDenDiff$ for every $K\le8$. At larger values of $\tau$, direct Monte Carlo estimates become less precise. For example, the relative standard error was $\ZkPlainNbFive$ at $K=5$ for the Euclidean prior in negative binomial regression. Across all flat-histogram runs, the estimated standard errors of $\log\hat Z_K$ were at most $\ZkSeFive$ for $K\le5$ and $\ZkSeEight$ for $K\le8$. For the calibrated affinity priors, $\log\hat Z_8$ was $-7.96$ (Gaussian location), $-21.02$ (negative binomial), $-9.84$ (Poisson) and $-26.69$ (OME). Omitting $Z_K$ would multiply the intended prior mass at $K$ by $Z_K$ before renormalization, favoring smaller $K$. By $Z_K(\tau)\le1$ and Jensen's inequality, $0\le-\log Z_K(\tau)\le\tau\{K(K-1)/2\}\,\E[-\log(1-\rho)]$, and all tables satisfy these bounds.

\subsection{Validation of the normalizing constants and sampler}\label{sec:s-recovery}\label{sec:s-brute}
With a constant likelihood and exact normalizing constants, the target marginal distribution of $K$ is $p_K$ for every $\tau$. With the estimated constants, the stationary probability of $K=k$ is proportional to $p_K(k)Z_k(\tau)/\hat Z_k$ (Proposition~\ref{prop:s-table}). We used this identity to assess the estimated constants, acceptance ratios and Jacobians jointly.

We set the likelihood to a constant, retained $n=30$ allocation variables, and ran four chains of $100{,}000$ sweeps with all moves enabled. For each prior $p_K$, we estimated $\delta$ by half the range over $\{k:p_K(k)\ge0.01\}$ of $\log\{\hat p(k)/p_K(k)\}$, where $\hat p(k)$ is the empirical frequency of $K=k$ pooled across chains. For every calibrated prior, $\hat\delta\le\VerifyDeltaMax$, giving $\tanh(\hat\delta/2)<0.065$. When the restriction $p_K(k)\ge0.01$ excludes some values of $k$, this quantity is a diagnostic for the retained values and does not bound the total variation distance between the full posteriors. For the slowly mixing Euclidean chains at $\tau=1000$ in negative binomial regression and OME, $\hat\delta\le0.28$. For the dynamic MFM and the sparse finite mixture with random $e_0$, the maximum absolute discrepancy between empirical and target probabilities was at most $\Num{verify.conc.max}$ across all entries (for the sparse finite mixture with fixed $K=8$, this applies to $\Kplus$).

We also checked the likelihood terms in the acceptance ratios using two Gaussian samples ($n=6$, $\Kmax=3$, $\tau=2$). One had three separated groups near $-3,0.4$ and $3.3$; the other had overlapping groups in $[-0.8,1.3]$. We compared four chains of $300{,}000$ sweeps against a reference calculation that enumerated all $k^{n}$ allocations and used $600{,}000$ prior draws for integration. For both Algorithm~\ref{alg:s-mcmc} and the dynamic MFM, the absolute discrepancy was at most $\PostcheckMaxDiff$ for every reported posterior probability of $K$ and $\Kplus$.

\subsection{Overlap probabilities for more than two components}\label{sec:s-pairs}
Using the prior draws from Section~\ref{sec:s-recovery}, we examined how often the overlap criterion was met when the strength calibrated for two components was applied to larger mixtures.
At $K=8$, the estimated probability that a randomly selected pair had $\OVL\le0.5$ under the calibrated affinity prior was $0.937$ for the Gaussian location model, $0.985$ for negative binomial regression, $0.988$ for Poisson regression and $0.930$ for the OME model.
The estimated probability that all $28$ pairs met the criterion ranged from $\Num{pall.aff.ome.k8}$ for the OME model to $\Num{pall.aff.poisson.k8}$ for Poisson regression.
\section{Methods for limiting redundant components}\label{sec:s-asweep}
This section reports the detailed comparator table, post hoc merging summary and convergence diagnostics behind Section~\ref{sec:sim} of the main text.

\subsection{Model comparison, predictive accuracy and calibration}\label{sec:s-devtables}\label{sec:s-spread}\label{sec:s-asw}
Table~\ref{tab:s-main-all} compares the two calibrated repulsive priors with four alternatives across \NSetW{} settings. Reducing the Dirichlet concentration to $a=0.01$ substantially reduced overestimation but increased the mean posterior probability of underestimation from $\Num{s6.sw.under.1.negbin}$ to $\Num{s6.nb.under.a001}$ in negative binomial regression (where the Dirichlet allocation penalty $\approx\log(1/a)=\Num{gain.cost}$ nats rivals the modest likelihood gain of the third component); across the sweep $a\in\{1,0.5,0.2,0.1,0.05,0.02,0.01\}$, no concentration matched both the overestimation ($\Num{s6.sw.over.aff.negbin}$) and underestimation ($\Num{s6.sw.under.aff.negbin}$) of the calibrated affinity prior at $a=1$.

Across the six settings, the calibrated affinity prior and the unpenalized reference fit ($a=1$, truncated Poisson prior on $K$) differed by at most $\Num{s8.ari.maxdiff.aff}$ in mean ARI and $\Num{s8.elpd.maxdiff.aff}$ in mean held-out ELPD per observation.
Relative to the same reference fit, absolute changes were at most $0.05$ in ARI and $0.005$ in held-out ELPD per observation for the Euclidean, small-$a$, sparse finite mixture and dynamic MFM fits, except for the Euclidean prior in Poisson regression with $n=50$, where ARI fell by $0.28$ and ELPD per observation by $0.358$. To assess model-specific calibration, we applied the strengths calibrated for Gaussian location (Euclidean, $\SimTauEucFix$ and affinity, $\SimTauAffFix$) to negative binomial regression under the truncated Poisson prior on $K$. Calibrating the affinity strength for this model instead of borrowing it from Gaussian location reduced the posterior probability of excess overlap from $0.23$ to $0.09$ and increased $\Pr(\Kplus=K_0\mid y)$ from $0.77$ to $0.81$ (the corresponding probabilities were $0.34$ and $0.70$ without repulsion and $0.29$ and $0.73$ with the transferred Euclidean strength $\tau=\SimTauEucFix$).

\begin{table}[tbp]
\centering
\caption{Comparison of methods for limiting redundant components across \NSetW{} simulation settings ($30$ data sets per setting). Panels~(a)--(c) use the truncated Poisson prior on $K$, except that the dynamic MFM uses a beta-negative-binomial prior and the sparse finite mixture fixes $K=8$. Panel~(d) compares four priors on $K$ via the mean per-dataset range of $\E(\Kplus\mid y)$. The first row of each panel reports the unpenalized baseline. For the remaining rows, (a)~reports the posterior probability of excess overlap, (b)~the relative reduction in overestimation, (c)~the absolute change in underestimation, and (d)~the ratio of the range to the baseline range. Negative values in~(b) indicate increased overestimation. Comparisons are suppressed when the baseline is below $0.10$ in~(b) or $0.3$ in~(d); dashes mark suppressed, inapplicable or unreported entries. Standard errors are at most $\Num{m5.se.viol}$ in~(a) and $\Num{m5.se.U}$ in~(c). $^{\dagger}$In negative binomial regression, the Euclidean prior was calibrated at $c=0.85$.}\label{tab:s-main-all}
\footnotesize\setlength{\tabcolsep}{1.8pt}
\begin{tabular}{@{}lcccccc@{}}
\toprule
Way of limiting redundancy & \shortstack{Gaussian\\location} & \shortstack{Gaussian,\\2 dim.} & \shortstack{Binomial\\regression} & \shortstack{Poisson,\\$n=600$} & \shortstack{Poisson,\\$n=50$} & \shortstack{Negative\\binomial}\\
\midrule
\multicolumn{7}{@{}l}{\emph{(a) Some pair of occupied components overlaps by more than $0.5$, $\Pr(\mathrm{OVL}_{\max}>0.5\mid y)$}}\\
\quad No repulsion & 0.29 & 0.33 & 0.27 & 0.02 & 0.06 & 0.34\\
\quad Euclidean, calibrated & 0.08 & 0.07 & 0.07 & 0.00 & 0.02 & 0.14$^{\dagger}$\\
\rowcolor[gray]{0.92}\quad \textbf{Affinity, calibrated} & 0.10 & 0.06 & 0.09 & 0.00 & 0.02 & 0.09\\
\addlinespace
\quad Dirichlet concentration $a=0.01$ & 0.03 & 0.03 & 0.03 & 0.00 & 0.02 & 0.08\\
\quad Merged after estimation & -- & -- & -- & -- & -- & --\\
\quad Sparse finite mixture & 0.18 & 0.18 & 0.17 & 0.02 & 0.04 & 0.25\\
\quad Dynamic MFM & 0.40 & 0.47 & 0.36 & 0.02 & 0.07 & 0.43\\
\midrule
\multicolumn{7}{@{}l}{\emph{(b) Overestimation, $\Pr(K_+>K_0\mid y)$ without repulsion and the share of it that is removed}}\\
\quad No repulsion & 0.37 & 0.38 & 0.34 & 0.03 & 0.13 & 0.21\\
\quad Euclidean, calibrated & 0.59 & 0.67 & 0.51 & -- & 0.56 & 0.67$^{\dagger}$\\
\rowcolor[gray]{0.92}\quad \textbf{Affinity, calibrated} & 0.50 & 0.71 & 0.46 & -- & 0.37 & 0.85\\
\addlinespace
\quad Dirichlet concentration $a=0.01$ & 0.85 & 0.90 & 0.83 & -- & 0.90 & 0.94\\
\quad Merged after estimation & 0.74 & 0.82 & 0.75 & -- & 0.26 & 0.90\\
\quad Sparse finite mixture & 0.32 & 0.39 & 0.24 & -- & 0.25 & 0.40\\
\quad Dynamic MFM & $-$0.28 & $-$0.38 & $-$0.25 & -- & $-$0.25 & $-$0.53\\
\midrule
\multicolumn{7}{@{}l}{\emph{(c) Underestimation, $\Pr(K_+<K_0\mid y)$ without repulsion and its change}}\\
\quad No repulsion & 0.00 & 0.00 & 0.00 & 0.00 & 0.00 & 0.09\\
\quad Euclidean, calibrated & 0.00 & 0.00 & 0.00 & 0.00 & +0.27 & +0.13$^{\dagger}$\\
\rowcolor[gray]{0.92}\quad \textbf{Affinity, calibrated} & 0.00 & 0.00 & 0.00 & 0.00 & 0.00 & +0.07\\
\addlinespace
\quad Dirichlet concentration $a=0.01$ & 0.00 & 0.00 & 0.00 & 0.00 & 0.00 & +0.43\\
\quad Merged after estimation & 0.00 & +0.04 & +0.01 & 0.00 & +0.02 & +0.22\\
\quad Sparse finite mixture & 0.00 & 0.00 & 0.00 & 0.00 & 0.00 & +0.15\\
\quad Dynamic MFM & 0.00 & 0.00 & 0.00 & 0.00 & 0.00 & $-$0.01\\
\midrule
\multicolumn{7}{@{}l}{\emph{(d) Range of $\mathbb{E}(K_+\mid y)$ over the four priors on $K$ without repulsion and its ratio}}\\
\quad No repulsion & 1.93 & 2.07 & 1.33 & 0.07 & 0.40 & 1.32\\
\quad Euclidean, calibrated & 0.18 & 0.18 & 0.26 & -- & 0.48 & 0.35$^{\dagger}$\\
\rowcolor[gray]{0.92}\quad \textbf{Affinity, calibrated} & 0.25 & 0.16 & 0.31 & -- & 0.40 & 0.15\\
\addlinespace
\quad Dirichlet concentration $a=0.01$ & 0.08 & 0.08 & 0.13 & -- & 0.15 & 0.24\\
\quad Merged after estimation & 0.04 & 0.10 & 0.08 & -- & 0.58 & 0.06\\
\quad Sparse finite mixture & -- & -- & -- & -- & -- & --\\
\quad Dynamic MFM & 0.75 & 0.76 & 0.85 & -- & 0.95 & 0.80\\
\bottomrule
\end{tabular} {}
\end{table}

\subsection{Post hoc merging}\label{sec:s-merge}
To compare soft repulsion against threshold-based post hoc merging, for each unpenalized posterior draw we form a graph with one vertex per occupied component and an edge for each pair with $\OVL>0.5$, and use the number of connected components as the merged count (Table~\ref{tab:s-main-all}). Note that \emph{cluster merging} groups components into one cluster label while retaining the unmerged mixture density, whereas \emph{component replacement} replaces a merged pair with a single component at the weight-averaged parameter (which collapses a bimodal density into a unimodal one when applied to genuine close components such as $N(\pm1.5,1)$ at $\OVL^{*}=0.10$ in Figure~\ref{fig:merge-illust} of the main text). Under the truncated Poisson prior on $K$, the posterior probability of overestimation after merging ranged from $\Num{mrg.Omin}$ to $\Num{mrg.Omax}$ and was lower than that under calibrated affinity in \Num{mrg.word.lowerO} of the \NSetW{} settings. In negative binomial regression, however, merging raised underestimation by $\Num{mrg.dU.negbin}$ (versus $+0.07$ for calibrated affinity), while raising it by at most $\Num{mrg.dU.others.max}$ in the other settings. Inspecting the $\Num{mm.n}$ negative binomial data sets shows why: the closest true pair has $\OVL=\Num{mm.true.ovl}$, and the posterior distribution of $\OVL$ for the matched pair frequently extends across $0.5$. Whenever the estimated overlap exceeds $0.5$, the rule merges those components, adding $\Num{mm.lo.dU.merge}$ underestimation even across the $\Num{mm.n.lo}$ data sets where the unpenalized sampler separates the pair in most draws (compared with $\Num{mm.lo.dU.aff}$ under calibrated affinity, and $\Num{mm.hi.dU.merge}$ versus $\Num{mm.hi.dU.aff}$ across the remaining $\Num{mm.n.hi}$ data sets).

\subsection{Convergence diagnostics for the simulation study}\label{sec:s-devconv}
We monitored rank-normalized split $\hat R$ for $\Kplus$ across four chains \citep{vehtari2021}. If $\hat R$ exceeded $1.05$, we reran the fit from scratch with twice and, if needed, four times the original number of sweeps. After these reruns, $\hat R$ exceeded $1.05$ in $\Num{flag.negbin.n}$ of $1{,}170$ negative binomial fits (maximum $\Num{flag.negbin.max}$): \Num{flag.negbin.breakdown}, and in only three fits across all other settings. Omitting these fits changed underestimation probabilities by at most $\Num{flag.maxdiff.U}$ and left overestimation unchanged to two decimals. Interpret the negative binomial results for the sparse finite mixtures in Table~\ref{tab:s-main-all} with caution, as $\Num{flag.nb.sparse.nbad}$ of $\Num{flag.nb.sparse.n}$ fits exceeded the threshold.
\section{Additional simulation results}\label{sec:s-more}
This section provides the exact model specifications and extended calibration diagnostics, comparisons with existing repulsive priors and six-component mixtures, and the close-pair, total-variation and reparameterization studies.

\subsection{Simulation models and calibration diagnostics}\label{sec:s-scales}
Table~\ref{tab:s-models} lists the component families and base priors $G_0$ for the baseline simulations and the OME analysis, together with the true component parameters for the baseline simulations, in which all mixture weights are equal.

\begin{table}[tbp]
\centering
\caption{Component families, base priors $G_0$ and true parameters for the baseline simulations (with equal mixture weights) and the OME analysis. The gamma distribution is parameterized by shape and rate. In the regression simulations, we draw covariates from $Q_0=N(0,1)$ and evaluate repulsion on $Q_R$, which assigns mass $1/12$ to each standard normal quantile at $(j-1/2)/12$, $j=1,\dots,12$. Here $\mathrm{expit}(u)=1/\{1+\exp(-u)\}$.}\label{tab:s-models}\label{tab:s-design}
\footnotesize\setlength{\tabcolsep}{3pt}
\begin{tabular}{@{}>{\raggedright\arraybackslash}p{1.9cm}>{\raggedright\arraybackslash}p{3.1cm}>{\raggedright\arraybackslash}p{4.3cm}>{\raggedright\arraybackslash}p{3.5cm}@{}}
\toprule
Model & Component $p(y\mid x,\theta)$ & True components & Base prior $G_0$\\
\midrule
Gaussian 1D & $N(\mu,1)$ & $\mu=-3,0,3$ & $N(0,4^{2})$\\
Gaussian 2D & $N(\mu,I_2)$ & vertices of an equilateral triangle centered at the origin with side length $2.2$ & $N(0,1.5^{2}I_2)$\\
Binomial & $\mathrm{Binomial}\{20,\mathrm{expit}(b_0+b_1x)\}$ & $(b_0,b_1)=(-1,0.6),(0,-0.4),(1,0.6)$ & $N(0,I_2)$\\
Poisson & $\mathrm{Poisson}\{\exp(b_0+b_1x)\}$ & $(b_0,b_1)=(1,0.5),(2,-0.3)$ & $N(0,3^{2}I_2)$\\
Negative binomial & $\mathrm{NB}\{\exp(b_0+b_1x),\phi\}$, $\theta=(b_0,b_1,\log\phi)$ & $(b_0,b_1,\phi)=(0,0.6,4),(1.6,0,4),(2.8,-0.5,8)$ & $b_0\sim N(1.8,1.5^{2})$, $b_1\sim N(0,1)$, $1/\phi\sim\mathrm{Gamma}(0.4,0.3)$\\
OME psychometric & product of binomial distributions (Section~\ref{sec:ome-model} of the main text) & --- & $b_0\sim N(0,2^{2})$, $b_1\sim N(2.5,1.5^{2})$, $\zeta\sim N(-3.5,1)$\\
\bottomrule
\end{tabular}
\end{table}

Minimizing the bound in Theorem~\ref{thm:calib} over $o_0$ gives upper bounds on $\tau^{*}$ of $\BoundTauDen$ for Gaussian location, $\BoundTauNb$ for negative binomial regression and $\BoundTauPoi$ for Poisson regression. These bounds are $\BoundRatioLo$ to $\BoundRatioHi$ times the corresponding calibrated strengths $\hat\tau$. In Poisson regression, the ratio of the calibrated prior density to the base density at the true parameter vector was $10^{\TrueConfPoiEucCal}$ for Euclidean repulsion and $10^{\TrueConfPoiAffCal}$ for affinity repulsion. In negative binomial regression, the largest estimated $\kappa$ on the Euclidean grid up to $\tau=1000$ was $\ReparamLogPmax$ with $\log\phi$, $\ReparamInvPmax$ with $1/\phi$, and $\ScaleAltEuc$ under a log-normal dispersion prior $\log\phi\sim N(1,1.5^{2})$; all fell short of $0.95$. By contrast, affinity reached $0.95$ at $\tau=\CalTauAffNb$ under either base prior. Omitting dispersion from the Euclidean distance reached $0.95$ only at $\tau=\ScaleNoDispTau$, strongly penalizing pairs within $\ScaleNoDispRadius$ prior SDs even though the true components lie $\NbTrueDistLo$--$\NbTrueDistHi$ SDs apart.

For Figure~\ref{fig:s-far}, we estimated $\kappa(\tau)$ for the Euclidean similarity up to $\tau=10^{9}$ using two million prior pairs stratified by standardized distance $d$. In negative binomial regression, $9\%$ of pairs with $d>6$ had $\OVL>0.5$. The estimated curve peaked at $\FarMaxNb$ near $\tau=\FarAtMaxNb$ and fell to $\FarNineNb$ at $\tau=10^{9}$, consistent with the limiting behavior in Proposition~\ref{prop:fail}(b). For OME, the first value on the extended Euclidean grid with $\hat\kappa(\tau)\ge0.95$ was $\tau=\FarReachOme$. In negative binomial regression, the Euclidean chains mixed poorly at $\tau=1000$ ($\hat R>1.05$ in $\NbEucShortBad/\NbEucShortN$ fits, and $\NbEucLongBad/\NbEucN$ at $4\times$ length) and at $\tau=\NbEucNinetyTau$ ($c=0.90$; $\NbEucNinetyRerunBad/\NbEucNinetyRerunN$ fits flagged up to $1.28\times10^{6}$ sweeps). We therefore used $\tau=\NbEFEucTau$ ($c=0.85$; $\NbEFEucBadPois/\NbEFEucNPois$ flagged) for the main comparison.

\begin{figure}[t]
\centering
\includegraphics[width=\textwidth]{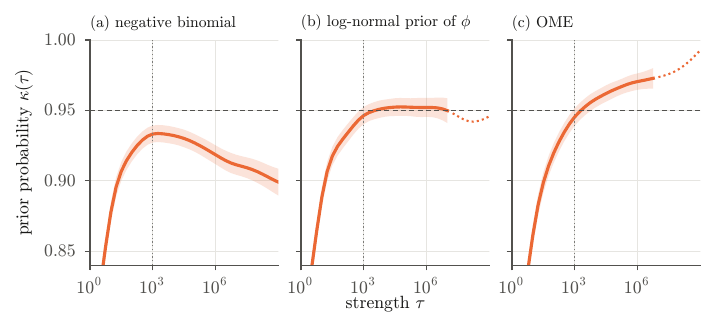}
\caption{Estimated prior probability $\hat\kappa(\tau)$ of $\OVL\le0.5$ for the Euclidean similarity up to $\tau=10^{9}$, from pairs stratified by standardized distance. Shaded bands show pointwise $95\%$ Monte Carlo intervals; dotted curve segments indicate that bins containing fewer than $300$ pairs account for more than $10\%$ of the total weight. The horizontal dashed line marks $c=0.95$ and the vertical dotted line marks $\tau=1000$. Panels show (a)~negative binomial regression (baseline prior), (b)~negative binomial regression with a lognormal prior on $\phi$, $\log\phi\sim N(1,1.5^{2})$, and (c)~OME psychometric functions.}\label{fig:s-far}
\end{figure}

\subsection{Comparison with two repulsive priors for Gaussian mixtures}\label{sec:s-xxresults}\label{sec:s-xx}
Table~\ref{tab:s-xx} compares the affinity prior with two existing priors for univariate Gaussian mixtures with $K_0=3$ or $6$: (i)~the prior of \citet{xie2020}, which replaces the product in~\eqref{eq:rep} by $\min_{k<k'}D_{kk'}/(d_0+D_{kk'})$ with $D_{kk'}=\|\theta_k-\theta_{k'}\|_2$ and $d_0=\ZkXxGZero$, the median pairwise distance under the base prior $N(0,4^{2})$ (we estimate $Z_K$ with Algorithm~\ref{alg:s-zk} using the corresponding ratio of repulsion factors, $\text{SE}\le\ZkXxSeEight$ for $\log\hat Z_K$); and (ii)~the quadratic moment prior of \citet{fuquene2019}, with pair factor $(\mu_k-\mu_{k'})^{2}$ and base prior $N(0,g)$. For two equally weighted unit-variance Gaussian components, $g=\Num{mom.g}$ gives a prior probability of $0.95$ of bimodality under the moment prior, corresponding to $\OVL^{*}\approx0.32$. Its exact Selberg normalizing constant is $Z_K=g^{K(K-1)/2}\prod_{j=1}^{K}j!$ \citep{forrester2008}. For $K_0=3$ under the truncated Poisson prior, matching both the calibration target $(0.32,0.95)$ and the base prior $N(0,g)$ increased the mean posterior probability of $\Kplus=K_0$ from $\Num{xx.pk.k3.poisson.aff}$ to $\Num{mom.pk.k3.poisson.aff32}$ for the affinity prior, compared with $\Num{mom.pk.k3.poisson.mom}$ for the moment prior. For $K_0=6$ under the same prior on $K$ and target $(0.32,0.95)$, this probability remained sensitive to the base prior $G_0$, ranging from $0.48$ with $N(0,g)$ to $0.78$ with $N(0,8^{2})$.

\begin{table}[tbp]
\centering
\caption{Posterior recovery probabilities and mean occupied component counts for univariate Gaussian mixtures ($K_0=3$ or $6$). Entries are averages over $30$ data sets, with standard errors in parentheses. The default base prior is $N(0,4^{2})$. For rows labeled $N(0,g)$ and for the moment prior, $g=\Num{mom.g}$. $^{\dagger}$Estimate from Table~\ref{tab:post} of the main text (standard error at most $\Num{s8.se.post}$).}\label{tab:s-xx}
\footnotesize\setlength{\tabcolsep}{3pt}
\begin{tabular}{@{}lcccc@{}}
\toprule
& \multicolumn{2}{c}{Truncated Poisson} & \multicolumn{2}{c}{Uniform}\\
\cmidrule(lr){2-3}\cmidrule(lr){4-5}
Prior & $\Pr(K_+=K_0)$ & $\mathbb{E}K_+$ & $\Pr(K_+=K_0)$ & $\mathbb{E}K_+$\\
\midrule
\multicolumn{5}{@{}l}{\emph{Gaussian location, $K_0=3$}}\\
\quad No repulsion & 0.63 (0.03) & 3.46 (0.04) & 0.14 (0.02) & 5.39 (0.10)\\
\quad Xie and Xu & 0.73 (0.03) & 3.32 (0.04) & 0.24 (0.03) & 4.98 (0.11)\\
\quad Moment prior & 0.95 (0.03) & 3.05 (0.03) & 0.88 (0.03) & 3.13 (0.04)\\
\quad Affinity, $(0.32,0.95)$, base $N(0,g)$ & 0.91 (0.03) & 3.10 (0.03) & 0.76 (0.04) & 3.28 (0.05)\\
\quad Affinity, calibrated $(0.5,0.95)$ & \Num{xx.pk.k3.poisson.aff}$^{\dagger}$ & 3.20 (0.04) & 0.52 (0.04) & 3.68 (0.07)\\
\addlinespace
\multicolumn{5}{@{}l}{\emph{Gaussian location, $K_0=6$}}\\
\quad No repulsion & 0.57 (0.03) & 6.54 (0.04) & 0.08 (0.01) & 7.53 (0.02)\\
\quad Xie and Xu & 0.69 (0.03) & 6.37 (0.04) & 0.16 (0.02) & 7.37 (0.04)\\
\quad Moment prior & 0.86 (0.03) & 6.15 (0.03) & 0.49 (0.04) & 6.64 (0.06)\\
\quad Affinity, $(0.32,0.95)$, base $N(0,g)$ & 0.48 (0.04) & 6.65 (0.06) & 0.08 (0.01) & 7.54 (0.03)\\
\quad Affinity, $(0.32,0.95)$, base $N(0,4^{2})$ & 0.72 (0.04) & 6.32 (0.05) & 0.23 (0.02) & 7.14 (0.05)\\
\quad Affinity, $(0.32,0.95)$, base $N(0,8^{2})$ & 0.78 (0.03) & 6.24 (0.03) & 0.31 (0.03) & 6.97 (0.05)\\
\quad Affinity, calibrated $(0.5,0.95)$ & 0.59 (0.03) & 6.50 (0.05) & 0.11 (0.01) & 7.45 (0.03)\\
\bottomrule
\end{tabular} {}
\end{table}

\subsection{Six-component Gaussian mixtures}\label{sec:s-sweep6}\label{sec:s-small}\label{sec:s-small6}
We used six equally weighted Gaussian components with unit variance and adjacent means spaced $3.3$ units apart, $\mu=(-8.25,-4.95,-1.65,1.65,4.95,8.25)$ (adjacent $\OVL=0.099$). Under the default $(0.5,0.95)$ calibration, the range of the mean posterior counts across the four priors on $K$ was $\GridR{dsix}{o05}{c095}$, compared with $\GridRZeroLo{dsix}$--$\GridRZeroHi{dsix}$ without repulsion. Among extra occupied components in draws with $\Kplus>6$ (under no repulsion and the uniform prior on $K$), the median overlap with the nearest of the six largest components was $\Num{extra.med.aff.pois}$, and a share $\Num{extra.below.aff.pois}$ fell below $0.5$, showing that some draws with extra components can satisfy the overlap threshold. For the affinity prior, the range was at most $\GridRMax{dsix}$ for each of the six combinations of $\OVL^{*}\in\{0.1,0.2,0.3\}$ and $c\in\{0.99,0.999\}$. With spacing $2.2$, $\mu=(-5.5,-3.3,-1.1,1.1,3.3,5.5)$ (adjacent $\OVL=0.271$), both repulsive priors reduced overestimation under all four priors on $K$ (Table~\ref{tab:s-small}), while the increase in underestimation was largest under the truncated Poisson prior.

\begin{table}[tbp]
\centering
\caption{Posterior summaries for six-component Gaussian mixtures ($n=600$, spacing $3.3$ or $2.2$), averaged over $30$ data sets. The four columns per measure correspond to the four priors on $K$. The sparse finite mixture fixes $K=8$, so we report one value per measure for spacing $3.3$.}\label{tab:s-small}
\footnotesize\setlength{\tabcolsep}{3pt}
\resizebox{\textwidth}{!}{\begin{tabular}{@{}lrrrrrrrrrrrr@{}}
\toprule
& \multicolumn{4}{c}{$\mathbb{E}(K_+\mid y)$} & \multicolumn{4}{c}{$\Pr(K_+<K_0\mid y)$} & \multicolumn{4}{c}{$\Pr(K_+>K_0\mid y)$}\\
\cmidrule(lr){2-5}\cmidrule(lr){6-9}\cmidrule(lr){10-13}
Prior & Pois. & Geom. & BNB & Unif. & Pois. & Geom. & BNB & Unif. & Pois. & Geom. & BNB & Unif.\\
\midrule
\multicolumn{13}{@{}l}{\emph{Six components, 3.3 apart (adjacent overlap $0.099$)}}\\
\quad No repulsion & 6.54 & 7.49 & 7.33 & 7.53 & 0.00 & 0.00 & 0.00 & 0.00 & 0.43 & 0.90 & 0.84 & 0.92\\
\quad Euclidean, calibrated & 6.42 & 7.31 & 7.13 & 7.36 & 0.00 & 0.00 & 0.00 & 0.00 & 0.36 & 0.84 & 0.76 & 0.86\\
\quad Affinity, calibrated & 6.50 & 7.41 & 7.24 & 7.45 & 0.00 & 0.00 & 0.00 & 0.00 & 0.41 & 0.88 & 0.81 & 0.89\\
\quad Sparse finite mixture & \multicolumn{4}{c}{6.12} & \multicolumn{4}{c}{0.00} & \multicolumn{4}{c}{0.12}\\
\addlinespace
\multicolumn{13}{@{}l}{\emph{Six components, 2.2 apart (adjacent overlap $0.271$)}}\\
\quad No repulsion & 6.10 & 7.47 & 7.26 & 7.51 & 0.27 & 0.01 & 0.03 & 0.01 & 0.29 & 0.89 & 0.81 & 0.91\\
\quad Euclidean, calibrated & 5.65 & 6.70 & 6.41 & 6.78 & 0.45 & 0.08 & 0.14 & 0.07 & 0.09 & 0.57 & 0.43 & 0.61\\
\quad Affinity, calibrated & 5.80 & 7.00 & 6.74 & 7.07 & 0.36 & 0.04 & 0.08 & 0.03 & 0.15 & 0.72 & 0.59 & 0.75\\
\bottomrule
\end{tabular}
}
\end{table}

\subsection{A close pair of components in three models}\label{sec:s-cp}
For the first experiment in Section~\ref{sec:sim-sweep} of the main text, we generated $10$ data sets of size $n=600$ for each of three models, using the base priors and designs in Table~\ref{tab:s-models}. Each mixture had three equally weighted components, with the first two having $\OVL=0.60$: Gaussian location ($\sigma=1$) with $\mu=0,1.05,-4$ (pairwise overlaps $0.60,0.05,0.01$); negative binomial regression with $(b_0,b_1,\phi)=(0,0.6,4),(1.03,0.3,4),(2.8,-0.5,8)$ (overlaps $0.60,0.19,0.09$); and Poisson regression with $(b_0,b_1)=(1,0.5),\allowbreak (1.58,0.3),\allowbreak (2.8,-0.6)$ (overlaps $0.60,0.21,0.15$). Lowering $\OVL^{*}$ from $0.7$ to $0.5$ at $c=0.95$ increased $\Pr(\Kplus=2\mid y)$ in all three models, and raising $c$ to $0.999$ at $\OVL^{*}=0.5$ increased it further, while mean ARI varied by at most $\Cp{dcp}{spread}{ari}$, $\Cp{ncp}{spread}{ari}$ and $\Cp{pcp}{spread}{ari}$, respectively.

\subsection{A power of the total variation distance}\label{sec:s-tv}
For Gaussian location mixtures, $\OVL$ is available in closed form. Using the pairwise factor $(1-\OVL)^{\tau}$ makes the two envelopes in Theorem~\ref{thm:calib}(i) coincide. At $(0.5,0.95)$, calibration gives $\hat\tau=\TvTau$ for this factor and $\ResTau{dens}{unif}{affcal}$ for the affinity factor. The two calibrated posteriors differed by at most $\TvAffPkMax$ in $\Pr(\Kplus=K_0\mid y)$ and $\TvAffKmMax$ in $\E(\Kplus\mid y)$ under both the truncated Poisson and uniform priors on $K$.

\subsection{Reparameterization of the Poisson regression}\label{sec:s-reparam}
Under the change of coordinates $(b_0,b_1)\mapsto(b_0,b_0+b_1)$, the calibrated affinity strength remained $\Num{reparam.tau.aff.orig}$, and the reported posterior summaries differed by at most $0.01$ across sample sizes and priors on $K$ (at $n=50$, $\Pr(\Kplus=K_0\mid y)=0.92$ vs.\ $0.91$ under truncated Poisson and $0.78$ vs.\ $0.78$ under uniform, with $\Pr(\Kplus<K_0\mid y)=0.00$ and $\text{ARI}=0.30$--$0.31$; at $n=600$, $0.98$ and $0.95$ in both coordinate systems). By contrast, after standardizing each coordinate by its prior SD in the new coordinates, the calibrated Euclidean strength fell from $\Num{reparam.tau.euc.orig}$ to $\Num{reparam.tau.euc.lin}$. At $n=50$, $\Pr(\Kplus=K_0\mid y)$ rose from $0.67$ to $0.72$ under the truncated Poisson prior and from $0.62$ to $0.69$ under the uniform prior (a change of $\Num{reparam.dpk.euc.max}$), while under the calibrated Euclidean prior $\Pr(\Kplus<K_0\mid y)$ fell from $0.27$ to $0.22$ and ARI rose from $0.05$ to $0.08$ (at $n=600$, uniform recovery moved from $0.98$ to $0.94$).
\section{Additional results for the OME data}\label{sec:s-ome}
This section provides the full comparator table, four-group ARI summary, preprocessing details and resampling checks for the OME application of Section~\ref{sec:ome} of the main text.

\subsection{Posterior summaries and agreement with the four groups}\label{sec:s-omek}\label{sec:s-omeari}
Table~\ref{tab:s-ome4} reports results for all methods, averaged over $10$ independent fits per prior on $K$ ($40$ fits per method with a variable $K$ prior). For Euclidean repulsion based on all parameters, $\hat\kappa$ first reached $0.95$ at $\tau=3162$ on the extended grid (Section~\ref{sec:s-scales}). We omit the results at this strength from Table~\ref{tab:s-ome4} because $\hat R$ for $\Kplus$ exceeded $1.05$ in $\OmeEucExtBad$ of $\OmeEucExtN$ fits of $80{,}000$ sweeps. At $\tau=1000$, $\Num{ome.euc.rhat.bad}$ of $\Num{ome.euc.rhat.n}$ all-parameter Euclidean fits had $\hat R>1.05$; no other fit reported in Table~\ref{tab:s-ome4} exceeded this threshold.

We restricted the four-group analysis to the $\OMEChildrenDesign$ of $77$ children with a single recorded OME group ($\OMEUnitsDesign$ profiles). We crossed noise condition with OME group to define four reference groups and computed the ARI between these groups and the estimated partition \citep{dahl2006}. Across the methods in Table~\ref{tab:s-ome4} under the truncated Poisson and uniform priors on $K$, the mean four-group ARI ranged from $0.39$ to $0.42$ ($\text{SE}\le0.02$). For comparison, grouping the profiles by noise condition alone gave an ARI of $\OMEAriCeil$ against the four reference groups. Across all $154$ profiles, the noise-condition ARI ranged from $\OmeAriLoAll$ to $\OmeAriHiAll$.

\begin{table}[tbp]
\centering
\caption{OME data. For each method, we report the mean of $\E(\Kplus\mid y)$ over $10$ runs for each prior on $K$; Range is the difference between the largest and smallest of these means. The final column gives the minimum and maximum mean ARI with the noise condition (across all $154$ profiles) over the same priors. Between-run SE is at most $\Num{ome.sek.max}$ for $\E(\Kplus\mid y)$ and $\Num{ome.sea.max}$ for ARI. Both Euclidean fits include the lapse parameter in the likelihood; ``without lapse'' excludes it only from the distance. $^{\dagger}$Maximum of the original grid ($\tau=1000$, $80{,}000$ sweeps). Sparse finite mixtures fix $K=8$.}\label{tab:s-ome4}
\footnotesize\setlength{\tabcolsep}{3pt}
\begin{tabular}{@{}lrcccccc@{}}
\toprule
& & \multicolumn{5}{c}{$\mathbb{E}(K_+\mid y)$} & ARI with the\\
\cmidrule(lr){3-7}
Prior & $\tau$ & Pois. & Geom. & BNB & Unif. & Range & noise condition\\
\midrule
No repulsion & -- & 2.46 & 3.73 & 2.84 & 3.94 & 1.48 & 0.53--0.58\\
No repulsion, merged & -- & 2.17 & 2.34 & 2.23 & 2.38 & 0.21 & --\\
No repulsion, $a=0.1$ & -- & 2.25 & 3.12 & 2.59 & 3.22 & 0.97 & 0.54--0.58\\
No repulsion, $a=0.01$ & -- & 2.04 & 2.18 & 2.10 & 2.20 & 0.16 & 0.54--0.56\\
\addlinespace
Sparse finite mixture & -- & \multicolumn{5}{c}{2.28} & 0.54\\
Sparse finite mixture, prior on $e_0$ & -- & \multicolumn{5}{c}{2.32} & 0.56\\
Dynamic MFM & -- & 2.33 & 3.34 & 2.65 & 3.53 & 1.20 & 0.54--0.56\\
\addlinespace
Euclidean, all parameters$^{\dagger}$ & 1000 & 2.26 & 2.73 & 2.38 & 2.81 & 0.55 & 0.54--0.57\\
Euclidean, without lapse & 9.89 & 2.42 & 2.93 & 2.60 & 2.98 & 0.56 & 0.54--0.55\\
Affinity, calibrated & 1.31 & 2.18 & 2.52 & 2.26 & 2.59 & 0.42 & 0.55--0.56\\
Affinity, calibrated, $a=0.01$ & 1.31 & 2.02 & 2.12 & 2.05 & 2.12 & 0.10 & 0.53--0.56\\
\bottomrule
\end{tabular} {}
\end{table}

\subsection{Preprocessing and computational details}\label{sec:s-omedetails}
The Rdatasets copy of \texttt{MASS::OME} contains $1{,}097$ rows for $77$ children (the MASS documentation notes $1{,}129$). We standardized loudness as $x=(\mathrm{Loud}-\OMELoudMean)/\OMELoudSd$. Grouping rows by child and noise condition yielded $154$ profiles. Each profile's log-likelihood is the sum of its row-level binomial log probabilities. For each design profile, we multiply the binomial affinities across its rows, and average these products over the $154$ profiles to obtain the design-averaged affinity. We estimate $\OVL$ only for calibration and redundancy checks, simulating $64$ profiles per component for each pair; calibration and validation each use $60{,}000$ prior pairs. Because $\ind\{\widehat{\OVL}\le0.5\}$ is nonlinear in $\widehat{\OVL}$, finite inner Monte Carlo noise can induce minor threshold misclassification near $0.5$, reducible by using more inner draws (e.g., $256$--$1{,}024$).

\subsection{Child-level resampling and single-profile checks}\label{sec:s-omeboot}
We used two resampling schemes to assess how repeated observations from the same child affected the range of $\E(\Kplus\mid y)$ across the four priors on $K$. First, we drew $30$ bootstrap samples of $77$ children each, retaining both profiles per sampled child while holding $\hat\tau$, $\hat Z_K$ and the $154$-profile design measure fixed. Across the $30$ resamples, the mean (SD) range was $1.34$ ($0.42$) without repulsion, $0.67$ ($0.39$) for all-parameter Euclidean at $\tau=1000$ ($20{,}000$ sweeps; $\hat R>1.05$ in $\OmeBoot{all}{badeuc}/120$ fits), $0.69$ ($0.33$) for Euclidean excluding lapse from the distance, and $0.51$ ($0.23$) for calibrated affinity, which yielded a smaller range than no repulsion in all $\OmeBoot{aff}{win}$ of $\OmeBoot{aff}{n}$ bootstrap samples. Second, in each of $20$ repetitions, we selected one of the two profiles at random for each child, yielding $77$ profiles with no repeated observations per child. The mean range dropped from $\OmeSingle{none}{mean}$ without repulsion to $\OmeSingle{eucnl}{mean}$ under Euclidean excluding lapse and $\OmeSingle{aff}{mean}$ under calibrated affinity, which yielded a smaller range than no repulsion in all $\OmeSingle{aff}{win}$ of $\OmeSingle{aff}{n}$ repetitions.

\phantomsection
\addcontentsline{toc}{section}{References}
\begingroup
\setlength{\bibsep}{2pt}
\bibliographystyle{overlap}
\bibliography{references}

\begin{thebibliography}{99}

\bibitem[Argiento and De~Iorio(2022)Argiento and De~Iorio]{argiento2022}
Argiento, R. and M.~De~Iorio (2022).
Is infinity that far? {A} {Bayesian} nonparametric perspective of finite mixture models.
\emph{The Annals of Statistics} \emph{50}(5), 2641--2663.

\bibitem[Atchad{\'e} and Liu(2010)Atchad{\'e} and Liu]{atchade2010}
Atchad{\'e}, Y.~F. and J.~S. Liu (2010).
The {Wang}--{Landau} algorithm in general state spaces: Applications and convergence analysis.
\emph{Statistica Sinica} \emph{20}(1), 209--233.

\bibitem[Baudry et~al.(2010)Baudry, Raftery, Celeux, Lo, and Gottardo]{baudry2010}
Baudry, J.-P., A.~E. Raftery, G.~Celeux, K.~Lo, and R.~Gottardo (2010).
Combining mixture components for clustering.
\emph{Journal of Computational and Graphical Statistics} \emph{19}(2), 332--353.

\bibitem[Beraha et~al.(2022)Beraha, Argiento, M{\o}ller, and Guglielmi]{beraha2022}
Beraha, M., R.~Argiento, J.~M{\o}ller, and A.~Guglielmi (2022).
{MCMC} computations for {Bayesian} mixture models using repulsive point processes.
\emph{Journal of Computational and Graphical Statistics} \emph{31}(2), 422--435.

\bibitem[Berger(1990)Berger]{berger1990}
Berger, J.~O. (1990).
Robust {B}ayesian analysis: Sensitivity to the prior.
\emph{Journal of Statistical Planning and Inference} \emph{25}(3), 303--328.

\bibitem[Bhattacharyya(1943)Bhattacharyya]{bhattacharyya1943}
Bhattacharyya, A. (1943).
On a measure of divergence between two statistical populations defined by their probability distributions.
\emph{Bulletin of the Calcutta Mathematical Society} \emph{35}, 99--109.

\bibitem[Cremaschi et~al.(2025)Cremaschi, Wertz, and De~Iorio]{cremaschi2025}
Cremaschi, A., T.~M. Wertz, and M.~De~Iorio (2025).
Repulsion, chaos, and equilibrium in mixture models.
\emph{Journal of the Royal Statistical Society Series B: Statistical Methodology} \emph{87}(2), 389--432.

\bibitem[Dahl(2006)Dahl]{dahl2006}
Dahl, D.~B. (2006).
Model-based clustering for expression data via a {Dirichlet} process mixture model.
In K.-A. Do, P.~M{\"u}ller, and M.~Vannucci (Eds.), \emph{Bayesian Inference for Gene Expression and Proteomics}, pp.~201--218.
Cambridge: Cambridge University Press.

\bibitem[Fr{\"u}hwirth-Schnatter(2006)Fr{\"u}hwirth-Schnatter]{fruh2006}
Fr{\"u}hwirth-Schnatter, S. (2006).
\emph{Finite Mixture and {Markov} Switching Models}.
Springer New York.

\bibitem[Fr{\"u}hwirth-Schnatter et~al.(2021)Fr{\"u}hwirth-Schnatter, Malsiner-Walli, and Gr{\"u}n]{fruhwirth2021}
Fr{\"u}hwirth-Schnatter, S., G.~Malsiner-Walli, and B.~Gr{\"u}n (2021).
Generalized mixtures of finite mixtures and telescoping sampling.
\emph{Bayesian Analysis} \emph{16}(4), 1279--1307.

\bibitem[F{\'u}quene et~al.(2019)F{\'u}quene, Steel, and Rossell]{fuquene2019}
F{\'u}quene, J., M.~Steel, and D.~Rossell (2019).
On choosing mixture components via non-local priors.
\emph{Journal of the Royal Statistical Society Series B: Statistical Methodology} \emph{81}(5), 809--837.

\bibitem[Gelman et~al.(2017)Gelman, Simpson, and Betancourt]{gelman2017}
Gelman, A., D.~Simpson, and M.~Betancourt (2017).
The prior can often only be understood in the context of the likelihood.
\emph{Entropy} \emph{19}(10), 555.

\bibitem[Grazian(2023)Grazian]{grazian2023}
Grazian, C. (2023).
Advances in {B}ayesian random partition models: A comprehensive review.
arXiv:2303.17182.

\bibitem[Hayashida and Sugasawa(2025)Hayashida and Sugasawa]{hayashida2025}
Hayashida, Y. and S.~Sugasawa (2025).
Repulsive $g$-priors for regression mixtures.
arXiv:2512.16276.

\bibitem[Huang and Ng(2026)Huang and Ng]{huang2026}
Huang, W. and T.~L.~J. Ng (2026).
{Bayesian} {Wasserstein} repulsive {Gaussian} mixture models.
\emph{Statistics and Computing} \emph{36}(4), 137.

\bibitem[Hubert and Arabie(1985)Hubert and Arabie]{hubert1985}
Hubert, L. and P.~Arabie (1985).
Comparing partitions.
\emph{Journal of Classification} \emph{2}(1), 193--218.

\bibitem[Inman and Bradley(1989)Inman and Bradley]{inman1989}
Inman, H.~F. and E.~L. Bradley, Jr. (1989).
The overlapping coefficient as a measure of agreement between probability distributions and point estimation of the overlap of two normal densities.
\emph{Communications in Statistics -- Theory and Methods} \emph{18}(10), 3851--3874.

\bibitem[Jebara et~al.(2004)Jebara, Kondor, and Howard]{jebara2004}
Jebara, T., R.~Kondor, and A.~Howard (2004).
Probability product kernels.
\emph{Journal of Machine Learning Research} \emph{5}, 819--844.

\bibitem[Kailath(1967)Kailath]{kailath1967}
Kailath, T. (1967).
The divergence and {Bhattacharyya} distance measures in signal selection.
\emph{IEEE Transactions on Communication Technology} \emph{15}(1), 52--60.

\bibitem[Maitra and Melnykov(2010)Maitra and Melnykov]{maitra2010}
Maitra, R. and V.~Melnykov (2010).
Simulating data to study performance of finite mixture modeling and clustering algorithms.
\emph{Journal of Computational and Graphical Statistics} \emph{19}(2), 354--376.

\bibitem[Matusita(1955)Matusita]{matusita1955}
Matusita, K. (1955).
Decision rules, based on the distance, for problems of fit, two samples, and estimation.
\emph{The Annals of Mathematical Statistics} \emph{26}(4), 631--640.

\bibitem[McLachlan and Peel(2000)McLachlan and Peel]{mcl2000}
McLachlan, G. and D.~Peel (2000).
\emph{Finite Mixture Models}.
Wiley.

\bibitem[Melnykov(2016)Melnykov]{melnykov2016}
Melnykov, V. (2016).
Merging mixture components for clustering through pairwise overlap.
\emph{Journal of Computational and Graphical Statistics} \emph{25}(1), 66--90.

\bibitem[Miller and Harrison(2018)Miller and Harrison]{miller2018}
Miller, J.~W. and M.~T. Harrison (2018).
Mixture models with a prior on the number of components.
\emph{Journal of the American Statistical Association} \emph{113}(521), 340--356.

\bibitem[Murray et~al.(2006)Murray, Ghahramani, and MacKay]{murray2006}
Murray, I., Z.~Ghahramani, and D.~J.~C. MacKay (2006).
{MCMC} for doubly-intractable distributions.
In \emph{Proceedings of the Twenty-Second Conference on Uncertainty in Artificial Intelligence}, pp.~359--366.
AUAI Press.

\bibitem[Nielsen and Boltz(2011)Nielsen and Boltz]{nielsen2011}
Nielsen, F. and S.~Boltz (2011).
The {Burbea}--{Rao} and {Bhattacharyya} centroids.
\emph{IEEE Transactions on Information Theory} \emph{57}(8), 5455--5466.

\bibitem[Petralia et~al.(2012)Petralia, Rao, and Dunson]{petralia2012}
Petralia, F., V.~Rao, and D.~B. Dunson (2012).
Repulsive mixtures.
In \emph{Advances in Neural Information Processing Systems 25}, pp.~1889--1897.
Curran Associates.

\bibitem[Prins(2012)Prins]{prins2012}
Prins, N. (2012).
The psychometric function: {T}he lapse rate revisited.
\emph{Journal of Vision} \emph{12}(6), 25.

\bibitem[Quinlan et~al.(2018)Quinlan, Page, and Quintana]{quinlan2018}
Quinlan, J.~J., G.~L. Page, and F.~A. Quintana (2018).
Density regression using repulsive distributions.
\emph{Journal of Statistical Computation and Simulation} \emph{88}(15), 2931--2947.

\bibitem[Quinlan et~al.(2017)Quinlan, Quintana, and Page]{quinlan2017}
Quinlan, J.~J., F.~A. Quintana, and G.~L. Page (2017).
Parsimonious hierarchical modeling using repulsive distributions.
arXiv:1701.04457.

\bibitem[Quinlan et~al.(2021)Quinlan, Quintana, and Page]{quinlan2021}
Quinlan, J.~J., F.~A. Quintana, and G.~L. Page (2021).
On a class of repulsive mixture models.
\emph{TEST} \emph{30}(2), 445--461.

\bibitem[Richardson and Green(1997)Richardson and Green]{richardson1997}
Richardson, S. and P.~J. Green (1997).
On {Bayesian} analysis of mixtures with an unknown number of components (with discussion).
\emph{Journal of the Royal Statistical Society Series B: Statistical Methodology} \emph{59}(4), 731--792.

\bibitem[Song et~al.(2025)Song, Camerlenghi, Shen, Guindani, and Beraha]{song2025}
Song, Z., F.~Camerlenghi, W.~Shen, M.~Guindani, and M.~Beraha (2025).
Repulsive mixture model with projection determinantal point process.
arXiv:2510.08838.

\bibitem[Tsybakov(2009)Tsybakov]{tsybakov2009}
Tsybakov, A.~B. (2009).
\emph{Introduction to Nonparametric Estimation}.
Springer New York.

\bibitem[Venables and Ripley(2002)Venables and Ripley]{venables2002}
Venables, W.~N. and B.~D. Ripley (2002).
\emph{Modern Applied Statistics with {S}} (4th ed.).
Springer New York.

\bibitem[Wang and Landau(2001)Wang and Landau]{wang2001}
Wang, F. and D.~P. Landau (2001).
Efficient, multiple-range random walk algorithm to calculate the density of states.
\emph{Physical Review Letters} \emph{86}(10), 2050--2053.

\bibitem[Weitzman(1970)Weitzman]{weitzman1970}
Weitzman, M.~S. (1970).
Measures of overlap of income distributions of white and {Negro} families in the {United States}.
Technical Paper 22, U.S. Bureau of the Census, Washington, DC.

\bibitem[Wichmann and Hill(2001)Wichmann and Hill]{wichmann2001}
Wichmann, F.~A. and N.~J. Hill (2001).
The psychometric function: {I}. {F}itting, sampling, and goodness of fit.
\emph{Perception \& Psychophysics} \emph{63}(8), 1293--1313.

\bibitem[Xie and Xu(2020)Xie and Xu]{xie2020}
Xie, F. and Y.~Xu (2020).
{Bayesian} repulsive {Gaussian} mixture model.
\emph{Journal of the American Statistical Association} \emph{115}(529), 187--203.

\bibitem[Xu et~al.(2016)Xu, M{\"u}ller, and Telesca]{xu2016}
Xu, Y., P.~M{\"u}ller, and D.~Telesca (2016).
{Bayesian} inference for latent biologic structure with determinantal point processes ({DPP}).
\emph{Biometrics} \emph{72}(3), 955--964.

\end{thebibliography}


\begin{thebibliography}{99}

\bibitem[Barron et~al.(1999)Barron, Schervish, and Wasserman]{barron1999}
Barron, A., M.~J. Schervish, and L.~Wasserman (1999).
The consistency of posterior distributions in nonparametric problems.
\emph{The Annals of Statistics} \emph{27}(2), 536--561.

\bibitem[Dahl(2006)Dahl]{dahl2006}
Dahl, D.~B. (2006).
Model-based clustering for expression data via a {Dirichlet} process mixture model.
In K.-A. Do, P.~M{\"u}ller, and M.~Vannucci (Eds.), \emph{Bayesian Inference for Gene Expression and Proteomics}, pp.~201--218.
Cambridge: Cambridge University Press.

\bibitem[Forrester and Warnaar(2008)Forrester and Warnaar]{forrester2008}
Forrester, P.~J. and S.~O. Warnaar (2008).
The importance of the {S}elberg integral.
\emph{Bulletin of the American Mathematical Society (N.S.)} \emph{45}(4), 489--534.

\bibitem[Fr{\"u}hwirth-Schnatter and Malsiner-Walli(2019)Fr{\"u}hwirth-Schnatter and Malsiner-Walli]{fruhwirth2019}
Fr{\"u}hwirth-Schnatter, S. and G.~Malsiner-Walli (2019).
From here to infinity: Sparse finite versus {Dirichlet} process mixtures in model-based clustering.
\emph{Advances in Data Analysis and Classification} \emph{13}(1), 33--64.

\bibitem[Fr{\"u}hwirth-Schnatter et~al.(2021)Fr{\"u}hwirth-Schnatter, Malsiner-Walli, and Gr{\"u}n]{fruhwirth2021}
Fr{\"u}hwirth-Schnatter, S., G.~Malsiner-Walli, and B.~Gr{\"u}n (2021).
Generalized mixtures of finite mixtures and telescoping sampling.
\emph{Bayesian Analysis} \emph{16}(4), 1279--1307.

\bibitem[F{\'u}quene et~al.(2019)F{\'u}quene, Steel, and Rossell]{fuquene2019}
F{\'u}quene, J., M.~Steel, and D.~Rossell (2019).
On choosing mixture components via non-local priors.
\emph{Journal of the Royal Statistical Society Series B: Statistical Methodology} \emph{81}(5), 809--837.

\bibitem[Ghosal and van~der Vaart(2017)Ghosal and van~der Vaart]{ghosal2017}
Ghosal, S. and A.~van~der Vaart (2017).
\emph{Fundamentals of Nonparametric {Bayesian} Inference}.
Cambridge University Press.

\bibitem[Hayashida and Sugasawa(2025)Hayashida and Sugasawa]{hayashida2025}
Hayashida, Y. and S.~Sugasawa (2025).
Repulsive $g$-priors for regression mixtures.
arXiv:2512.16276.

\bibitem[Johnson and Rossell(2010)Johnson and Rossell]{johnson2010}
Johnson, V.~E. and D.~Rossell (2010).
On the use of non-local prior densities in {Bayesian} hypothesis tests.
\emph{Journal of the Royal Statistical Society Series B: Statistical Methodology} \emph{72}(2), 143--170.

\bibitem[Vehtari et~al.(2021)Vehtari, Gelman, Simpson, Carpenter, and B{\"u}rkner]{vehtari2021}
Vehtari, A., A.~Gelman, D.~Simpson, B.~Carpenter, and P.-C. B{\"u}rkner (2021).
Rank-normalization, folding, and localization: {A}n improved $\widehat{R}$ for assessing convergence of {MCMC} (with discussion).
\emph{Bayesian Analysis} \emph{16}(2), 667--718.

\bibitem[Xie and Xu(2020)Xie and Xu]{xie2020}
Xie, F. and Y.~Xu (2020).
{Bayesian} repulsive {Gaussian} mixture model.
\emph{Journal of the American Statistical Association} \emph{115}(529), 187--203.

\end{thebibliography}
\endgroup
\end{referenceunit}
\end{document}